\documentclass[prb,twocolumn,superscriptaddress,floatfix,showkeys]{revtex4-1}

\usepackage{amsmath}
\usepackage{comment}
\usepackage{bm}
\usepackage{tikz}
\usepackage{pgfplots}
\usepackage{mathalpha}
\pgfplotsset{compat=1.18}
\usetikzlibrary{arrows.meta, positioning, patterns, decorations.pathreplacing}

\definecolor{harmgray}{RGB}{120,120,120}

\definecolor{expblack}{RGB}{25,25,25}
\definecolor{dvptblue}{RGB}{0,90,170}
\definecolor{vcired}{RGB}{200,45,45}
\definecolor{vscfgreen}{RGB}{30,145,80}
\definecolor{harmgray}{RGB}{130,130,130}
\definecolor{q1col}{RGB}{30,60,120}
\definecolor{q2col}{RGB}{210,95,20}
\definecolor{q3col}{RGB}{135,45,155}

\usepackage{graphicx}
\usepackage{dcolumn}
\usepackage{bm}
\usepackage{hyperref}
\usepackage[english]{babel}
\usepackage{color}
\usepackage{soul}
\usepackage{braket}
\usepackage{tikz}
\usetikzlibrary{decorations.pathmorphing, positioning, calc}

\begin{document}

\title{Multiphonon Infrared Spectra of Solids from a Perturbative Treatment of Local Anharmonicity}

\author{Davide Mitoli}
\email{davide.mitoli@unito.it}
\affiliation{Dipartimento di Chimica, Universit\`{a} di Torino, via Giuria 5, 10125 Torino, Italy}

\author{Jefferson Maul}
\affiliation{Dipartimento di Chimica, Universit\`{a} di Torino, via Giuria 5, 10125 Torino, Italy}
\affiliation{Academic Directorate of Sciences (DIACC), Natal-Central Campus (CNAT), Federal Institute of Education, Science and Technology of Rio Grande do Norte (IFRN), Av. Senador Salgado Filho, 1559, Tirol, Natal, RN, 59015-000, Brazil}

\author{Alessandro Erba}
\email{alessandro.erba@unito.it}
\affiliation{Dipartimento di Chimica, Universit\`{a} di Torino, via Giuria 5, 10125 Torino, Italy}

\date{\today}

\begin{abstract}
First-principles simulations of multiquantum infrared (IR) spectra in crystalline solids remain challenging as standard double-harmonic treatments miss overtones and combination bands altogether, Brillouin-zone-sampled one-loop Green's-function approaches place two-phonon satellites at unshifted sums of fundamentals while omitting three-quantum excitations, and variational $\Gamma$-point configuration-interaction schemes scale combinatorially with the number of coupled modes. Here, we develop a periodic second-order vibrational perturbation theory (VPT2) formulation for computing multiquantum IR spectra of crystalline solids within the local ($\Gamma$-point) approximation. Working directly in the multimode harmonic Fock space up to three-quantum excitations on a three-mode quartic force field, the method evaluates state-specific second-order energies and perturbed transition dipoles on the fly, while filtering near-singular couplings through deperturbation (DVPT2) or restoring them variationally via quasi-degenerate perturbation theory (VQDPT2). A diagrammatic comparison with many-body Green's-function formulations shows that DVPT2 naturally incorporates the internal two-phonon vertex ladder responsible for intrinsic overtone and combination anharmonic shifts, as well as the two-loop sunset and iterated-cubic channels that give three-quantum transitions mechanical IR intensity. This local wavefunction framework is tailored to weakly dispersive vibrations -- such as intramolecular modes in molecular crystals and X--H stretches in hydrous minerals -- whose large on-site anharmonicity detaches multiquantum excitations from the multiphonon continuum as sharp, localized bound states (biphonons). Benchmarks against low-temperature experimental spectra for brucite [$\mathrm{Mg(OH)_2}$] and crystalline nitrous oxide ($\mathrm{N_2O}$) demonstrate quantitative accuracy for bound two- and three-quantum band positions and Darling--Dennison intensity redistribution and capture the full multiphonon progression of solid $\mathrm{N_2O}$ across three orders of magnitude in intensity.
\end{abstract}

\maketitle

\section{Introduction}
\label{sec:intro}

First-principles simulations of vibrational spectra have become indispensable for interpreting infrared (IR) measurements on crystalline solids, guiding structural characterization and the assignment of complex spectral features.\cite{grunenberg2011computational, jansen2021computational, barone2021computational} Routine solid-state calculations rely on the double-harmonic approximation, in which phonon frequencies are obtained from second derivatives of the energy and IR intensities from Born effective charges evaluated at the center of the Brillouin zone (BZ), $\Gamma$.\cite{baroni2001phonons} Because the momentum of an IR photon is negligible on the BZ scale, first-order absorption probes only $\Gamma$ phonons, and harmonic spectra are $\Gamma$-only by construction. While effective for mode assignment, the harmonic framework systematically overestimates high-frequency stretching modes, most markedly for X--H stretches,\cite{merrick2007evaluation,tosoni2005quantum,pascale2004vibrational,balan2022molecular} and misses all features of anharmonic origin: anharmonic frequency shifts, overtones and combination bands, and Fermi and Darling--Dennison resonances.\cite{wilson1955molecular,dows1973two,agranovich1985effects,bogani1984fermi} Simulating them from first principles requires higher-order terms of the potential energy surface (PES), a demanding task in periodic systems because of the high dimensionality of the space of crystal normal modes.

Several {\it ab initio} strategies have been developed to include anharmonicity in periodic systems, each balancing physical rigor against computational cost. Ab initio molecular dynamics (AIMD) and standard temperature-dependent effective potentials (TDEP) capture the anharmonicity of the potential via finite-temperature molecular dynamics trajectories,\cite{silvestrelli1997ab,thomas2013computing,ditler2022vibrational,hellman2013temperature} but treat the nuclei classically, thus missing zero-point nuclear quantum effects, and resolve weak overtone and combination features against thermal noise only with difficulty. Treatments that incorporate quantum nuclear motion include the self-consistent phonon (SCP) method,\cite{PhysRevB.1.572,tadano2015self} the stochastic self-consistent harmonic approximation (SSCHA),\cite{errea2014anharmonic,PhysRevB.96.014111,monacelli2021stochastic} the stochastic variant of TDEP (sTDEP),\cite{PhysRevB.95.014302} the vibrational self-consistent field (VSCF),\cite{monserrat2013anharmonic,PARTII_ANHARM} and the vibrational configuration-interaction (VCI).\cite{PARTII_ANHARM,mitoli2026fermi} The first three natively sample anharmonic couplings over the whole BZ and target mainly renormalized phonons and thermodynamic properties. The VSCF and VCI implementations in \textsc{Crystal}, instead, primarily target vibrational spectra while ``locally'' restricting the treatment of anharmonicity among phonons at the center of the BZ, \(\Gamma \).~\cite{PARTI_ANHARM, mitoli2023anharmonic, carbonniere2020calculation, mitoli2024first,mitoli2025anharmonic} Alongside these non-perturbative schemes, full-BZ diagrammatic perturbation theory -- evaluating the lowest-order tadpole, loop, and bubble phonon self-energy diagrams via density-functional perturbation theory -- has been widely used to compute renormalized phonon frequencies, linewidths, and spectral functions.\cite{lazzeri2003anharmonic,paulatto2013anharmonic,paulatto2015first}

While restricting anharmonicity to \(\Gamma \) is not justified {\it a priori}, it emerges as an efficient and accurate strategy whenever sharp spectral features, rather than broad continua, are targeted. In a crystal, cubic and quartic terms of the potential couple phonons of different wave vectors, making two-phonon states built from \(({\bf q},-{\bf q})\) pairs optically accessible across the entire BZ due to their vanishing total momentum. Consequently, overtones and combination bands (i.e., two-phonon features) generally form continua whose widths reflect phonon dispersion, while \(\Gamma \) phonons themselves are renormalized by coupling to modes at all wave vectors. Explicit BZ sampling is therefore indispensable whenever dispersive multi-phonon processes dominate -- such as the mid-IR lattice absorption of homopolar semiconductors like Si and Ge,\cite{lax1955infrared, deinzer2004two} or the two-phonon shoulders flanking the Reststrahlen band of polar crystals like MgO\cite{sun2008infrared} -- as well as for thermodynamic properties, which average over the full phonon spectrum.

For sharp spectral features, however, a local \(\Gamma \)-point description is often sufficient. Whenever the anharmonic shift of a two-phonon state exceeds the bandwidth of the corresponding two-phonon continuum, the overtone or combination band splits off as a bound state (biphonon) whose energy is governed primarily by the on-site anharmonicity of a single structural unit, much like in an isolated molecule.\cite{cohen1969two, kimball1981anharmonicity} This regime is characteristic of localized, weakly dispersive vibrations, such as the intramolecular modes of molecular crystals and the X--H stretches of hydrous minerals. Consistently, $\Gamma$-point VCI has reproduced anharmonic frequencies and IR and Raman intensities across a variety of solids with high accuracy, capturing the coupled O--H stretches of ice XI,\cite{schireman2022anharmonic} Fermi and Darling--Dennison resonances in molecular crystals,\cite{mitoli2024first, mitoli2026fermi} and strongly anharmonic double-well modes in the terahertz region.\cite{mitoli2025anharmonic} At the same time, the boundary of this local picture is well defined: combination bands coupling localized modes to strongly dispersive lattice phonons remain unbound two-phonon states whose line shapes reflect the two-phonon density of states,\cite{balan2022molecular} of which a \(\Gamma \)-only treatment captures only the \({\bf q}={\bf 0}\) component.

Beyond their efficiency for sharp bound states, wavefunction-based $\Gamma$-point methods also offer a distinct advantage over Brillouin-zone-sampled Green's-function approaches -- such as perturbative self-energy methods,~\cite{lazzeri2003anharmonic,paulatto2015first,paulatto2013anharmonic} SCP,~\cite{tadano2018first} and TD-SSCHA~\cite{PhysRevB.96.014111,monacelli2021time,lihm2021gaussian} -- in describing multiquantum excitations. In practical solid-state implementations of these frameworks, dynamical spectral functions and IR responses are evaluated either by truncating the phonon self-energy at the bare one-loop (bubble) level or, in TD-SSCHA linear response, by dressing the two-phonon propagator with the SSCHA-averaged four-phonon vertex in an RPA-like series between cubic vertices. Bare one-loop schemes place two-phonon satellites at the unshifted sums of the single-phonon fundamentals; the TD-SSCHA resummation adds the contact four-phonon interaction between the two propagators, but still omits the cubic-exchange ladder corrections required for the complete anharmonic shifts of bound two-phonon states (see Sec.~\ref{sec:diagrams}). As a result, (i) the intrinsic anharmonic shifts of bound overtones and combination bands are missed entirely at the one-loop level and recovered only partially in TD-SSCHA, and (ii), since both schemes close the self-energy at the two-phonon level, three-quantum excitations are omitted unless computationally prohibitive two-loop self-energy diagrams are explicitly incorporated. By contrast, working directly in the multimode vibrational state space captures both the intrinsic anharmonic shifts of bound overtones and combinations and the quartic and second-order cubic couplings that mix bright fundamentals with three-quantum states,~\cite{quack1990spectra,bloino2012second,bloino2015anharmonic} enabling them to borrow IR intensity even when only mechanical anharmonicity is included.

Even within the local approximation, capturing multiquantum spectra remains challenging for existing $\Gamma$-point wavefunction approaches. Mean-field VSCF calculations are computationally inexpensive and yield partial anharmonic shifts for fundamental transitions, but -- because they rely on a single-configuration Hartree-product wavefunction -- they miss off-diagonal mode mixing and produce no multiquantum IR features within the linear-dipole approximation. Correlated variational methods such as VCI recover both accurate multiquantum shifts and intensities, yet the number of vibrational configurations grows combinatorially with the number of coupled modes, restricting their routine application to small unit cells or selected subsets of modes. Second-order vibrational perturbation theory (VPT2) offers a far more economical alternative while retaining comparable accuracy.\cite{barone2005anharmonic,bloino2012second} In its deperturbed (DVPT2) and quasi-degenerate (VQDPT2) formulations, where near-degenerate couplings are respectively removed from the perturbative sums or treated variationally within small polyad subspaces, it has long served as a standard tool for the anharmonic spectroscopy of isolated molecules,\cite{mendolicchio2021general, mendolicchio2022perturb} yet its application to periodic solids remains rare.\cite{mitoli2025anharmonicity} In this work, we develop a periodic VPT2 formulation, natively implemented in the \textsc{Crystal} program, that computes anharmonic IR spectra encompassing fundamentals, overtones, and combination bands from the mechanical anharmonicity of $\Gamma$-point phonons. We benchmark this approach against VSCF calculations and low-temperature experimental spectra for two prototypical systems: brucite [\(\mathrm{Mg(OH)}_{\mathrm{2}}\)], a benchmark layered mineral for localized O--H stretching anharmonicity,\cite{pascale2004vibrational, ugliengo2009role,balan2022molecular} and crystalline \(\mathrm{N}_{\mathrm{2}}\mathrm{O}\), which exhibits a rich intramolecular overtone and combination band structure.\cite{gellini1997three, hudson2017infrared}

\section{Theory}

We describe lattice dynamics within the Born--Oppenheimer approximation (using atomic units, $\hbar = 1$, throughout). Vibrational states satisfy the nuclear Schr\"odinger equation, $\hat H\ket{s} = E_s\ket{s}$, with $\hat H = \hat T + \hat V$, where $\hat T$ and $\hat V$ are the nuclear kinetic and potential energy operators, respectively. Below, we introduce the anharmonic expansion of the potential energy surface (PES) and the local ($\Gamma$-point) approximation, the perturbative treatment of the anharmonic couplings and IR intensities, and a diagrammatic comparison with many-body Green's-function approaches.

Expanding the PES in a Taylor series around the equilibrium geometry in terms of the mass-weighted harmonic phonon normal coordinates $Q_{i{\bf q}}$ (of branch index $i$, wave vector ${\bf q}$ in the first Brillouin zone, and harmonic frequency $\omega_{i{\bf q}}$) gives
\begin{eqnarray}
    \label{eq:taylorq}  
    \hat V &=&  \frac12 \sum_{i{\bf q}} \omega_{i{\bf q}}^2 |\hat{Q}_{i{\bf q}}|^2\nonumber \\
           &+& \frac1{3!} \sum_{i{\bf q}, j{\bf q}', k{\bf q}''} \Phi_{i{\bf q}\, j{\bf q}'\, k{\bf q}''}\,
             \hat{Q}_{i{\bf q}} \hat{Q}_{j{\bf q}'} \hat{Q}_{k{\bf q}''} \nonumber \\
           & +& \frac1{4!} \sum_{i{\bf q}, j{\bf q}', k{\bf q}'', l{\bf q}'''}
             \Phi_{i{\bf q}\, j{\bf q}'\, k{\bf q}''\, l{\bf q}'''}\,
             \hat{Q}_{i{\bf q}} \hat{Q}_{j{\bf q}'} \hat{Q}_{k{\bf q}''} \hat{Q}_{l{\bf q}'''} \nonumber \\
             &+& \cdots \; ,
\end{eqnarray}
where the cubic and quartic interatomic force constants (IFCs) are third and fourth derivatives of the electronic energy $E$ at equilibrium.
Translational symmetry requires the cubic and quartic force constants to vanish unless ${\bf q}+{\bf q}'+{\bf q}''$ and ${\bf q}+{\bf q}'+{\bf q}''+{\bf q}'''$, respectively, equal a reciprocal-lattice vector ${\bf G}$. The cubic terms therefore couple each $\Gamma$ phonon to all zero-momentum pairs $({\bf q},-{\bf q})$ across the BZ (and the quartic terms to all triplets with ${\bf q}+{\bf q}'+{\bf q}''={\bf G}$), so that the anharmonic dressing of a $\Gamma$ state generally receives contributions from the entire zone. Moreover, two-phonon states $\ket{1_{i{\bf q}}1_{j,-{\bf q}}}$ carry zero total crystal momentum and are optically accessible at every ${\bf q}$; their energies $\omega_{i{\bf q}}+\omega_{j,-{\bf q}}$ form a two-phonon continuum whose width is governed by the dispersion of the two branches.

In the \emph{local} approximation adopted here, only $\Gamma$-point phonons are retained, i.e., all force constants involving ${\bf q}\neq{\bf 0}$ are neglected. Dispersion then plays no role, and each mode is treated as a localized, molecule-like oscillator of the crystal. As discussed in the Introduction, this approximation is well suited for weakly dispersive vibrations---such as X--H stretches or intramolecular modes of molecular crystals---and is particularly accurate for overtones and combinations whenever the anharmonic shift detaches the level from the corresponding multiphonon continuum as a bound state. In what follows, we drop the ${\bf q}={\bf 0}$ labels -- writing $Q_i\equiv Q_{i{\bf 0}}$, $\omega_i\equiv\omega_{i{\bf 0}}$, and $\Phi_{ijk}\equiv\Phi_{i{\bf 0}\,j{\bf 0}\,k{\bf 0}}$ (and analogously for the quartic constants) -- and restrict the expansion to a subset of $M$ active modes relevant to the spectral region of interest. The potential is truncated at fourth order and retains force constants involving at most three distinct modes, corresponding to the 3M4T representation of Ref.~\citenum{PARTI_ANHARM}; four-mode quartic terms (\(\Phi _{ijkl}\)) are neglected, as they vanish identically in the VPT2 energies and contribute only weakly at second order to the mechanical IR intensities of three-mode combination bands (see Appendix~\ref{app:intensities}). In our implementation in \textsc{Crystal}, the $\Gamma$-point harmonic frequencies and normal coordinates are obtained by diagonalizing the mass-weighted Hessian of the primitive cell. The cubic and quartic force constants are then evaluated via finite differences of analytical energy gradients at nuclear configurations displaced along the $\Gamma$-point normal coordinates within the primitive cell itself.\cite{PARTI_ANHARM} Because no supercell calculations are required and point-group symmetry is exploited to minimize the number of single-point gradient evaluations,~\cite{mitoli2023anharmonic} the entire approach maintains a remarkably low computational footprint.

\subsection{Second-Order Vibrational Perturbation Theory}

Following the second-order vibrational perturbation theory (VPT2) of Barone and collaborators,\cite{barone2005anharmonic,bloino2012second} the Hamiltonian is partitioned as $\hat H = \hat H^{(0)} + \lambda \hat{H}^{(1)} + \lambda^2 \hat{H}^{(2)}$, where $\lambda$ is the perturbation parameter, $\hat{H}^{(0)} = \sum_{i=1}^M \frac{1}{2}(-\partial^2/\partial Q_i^2 + \omega_i^2 Q_i^2)$ is the unperturbed harmonic Hamiltonian with eigenstates $\ket{{\bf n}^{(0)}} = \bigotimes_{i=1}^M \ket{n_i}$ labeled by the occupation-number vector ${\bf n}=(n_1,\dots,n_M)$ and energies $E^{(0)}_{\bf n} = \sum_{i=1}^M \omega_i(n_i + \tfrac{1}{2})$, and $\hat{H}^{(1)}$ and $\hat{H}^{(2)}$ are the cubic and quartic terms of Eq.~\eqref{eq:taylorq} restricted to the $M$ active $\Gamma$-point modes, respectively. Since the force constants are symmetric in their indices, it is convenient to write every distinct product of coordinates once:
\begin{widetext}
\begin{align}
    \label{eq:H1}
    \hat{H}^{(1)} &= \sum_i \frac{\Phi_{iii}} {6} \hat{Q}_i^3
                   + \sum_{i<j}\left(\frac{\Phi_{iij}}{2} \hat{Q}_i^2 \hat{Q}_j + \frac{\Phi_{ijj}}{2} \hat{Q}_i \hat{Q}_j^2 \right)
                   + \sum_{i<j<k}\Phi_{ijk} \hat{Q}_i \hat{Q}_j \hat{Q}_k, \\
    \label{eq:H2}
    \hat{H}^{(2)} &= \sum_i \frac{\Phi_{iiii}}{24} \hat{Q}_i^4
                   + \sum_{i<j}\left(\frac{\Phi_{iiij}}{6} \hat{Q}_i^3 \hat{Q}_j + \frac{\Phi_{ijjj}}{6} \hat{Q}_i \hat{Q}_j^3
                   + \frac{\Phi_{iijj}}{4} \hat{Q}_i^2  \hat{Q}_j^2\right) \nonumber\\
            &\quad + \sum_{i<j<k}\left(\frac{\Phi_{iijk}}{2} \hat{Q}_i^2 \hat{Q}_j \hat{Q}_k + \frac{\Phi_{ijjk}}{2} \hat{Q}_i \hat{Q}_j^2 \hat{Q}_k
 + \frac{\Phi_{ijkk}}{2} \hat{Q}_i \hat{Q}_j \hat{Q}_k^2\right). 
\end{align}
\end{widetext}
States and energies are expanded to second order in $\lambda$: $\ket{\bf n} = \ket{{\bf n}^{(0)}} + \lambda \ket{{\bf n}^{(1)}} + \lambda^2 \ket{{\bf n}^{(2)}}$ and $E_{\bf n} = E^{(0)}_{\bf n} + \lambda E^{(1)}_{\bf n} + \lambda^2 E^{(2)}_{\bf n}$.
Within nondegenerate Rayleigh--Schr\"odinger perturbation theory,
\begin{align}
    \label{eq:RSPT_E1}
    E^{(1)}_{\bf n} &= \braket{{\bf n}^{(0)} | \hat{H}^{(1)} | {\bf n}^{(0)}}, \\
    \label{eq:RSPT_E2}
    E^{(2)}_{\bf n} &= \underbrace{\braket{{\bf n}^{(0)} | \hat{H}^{(2)} | {\bf n}^{(0)}}}_{E^{\mathrm{quart}}_{{\bf n}}} 
    + \underbrace{\sum_{\bf m} {}^{'} \frac{\left| \braket{{\bf n}^{(0)} | \hat{H}^{(1)} |
    {\bf m}^{(0)}} \right|^2}
    {E^{(0)}_{\bf n} - E^{(0)}_{\bf m}}}_{E^{\mathrm{cub}}_{{\bf n}}},\\
    \label{eq:RSPT_n1}
    \ket{{\bf n}^{(1)}} &= \sum_{\bf m}{}^{'} \frac{\braket{{\bf m}^{(0)} |
    \hat{H}^{(1)} | {\bf n}^{(0)}}} {E^{(0)}_{\bf n} - E^{(0)}_{\bf m}} \ket{{\bf m}^{(0)}}, \\
    \label{eq:RSPT_n2}
    \ket{{\bf n}^{(2)}} &= \sum_{\bf m}{}^{'} 
    \left[ 
        \frac{\braket{{\bf m}^{(0)} | \hat{H}^{(2)} |{\bf n}^{(0)}}} 
        {E^{(0)}_{\bf n} - E^{(0)}_{\bf m}}\right. \nonumber \\
        &\left.+ \sum_{\bf l}{}^{'} \frac{\braket{{\bf m}^{(0)} | \hat{H}^{(1)} |{\bf
            l}^{(0)}}
        \braket{{\bf l}^{(0)} | \hat{H}^{(1)} | {\bf n}^{(0)}}} 
        {(E^{(0)}_{\bf n} - E^{(0)}_{\bf m}) (E^{(0)}_{\bf n} - E^{(0)}_{\bf l})} 
    \right]
    \ket{{\bf m}^{(0)}}, 
\end{align}
where the primed sums run over all configurations with $E^{(0)}_{\bf m} \neq E^{(0)}_{\bf n}$ (near-degenerate couplings are discussed below). Formally these sums extend over the whole configuration space. In practice, the structure of $\hat{H}^{(1)}$ and $\hat{H}^{(2)}$, polynomials of low order in the coordinates acting on at most three modes, restricts them to a finite and small set of states that can be enumerated directly from $\ket{{\bf n}^{(0)}}$. Evaluating Eqs.~(\ref{eq:RSPT_E1})--(\ref{eq:RSPT_n2}) over this set gives a closed-form VPT2, with no truncation of the intermediate configuration space, which we now derive.

\subsubsection{Matrix Elements}

Any unperturbed state coupled to $\ket{{\bf n}^{(0)}}$ is written as $\ket{({\bf n}+{\bm \delta})^{(0)}}$, where the shift ${\bm \delta}$ changes the occupations of a few modes; ${\bf 1}_i$ denotes the vector with a one in position $i$, so that $\ket{({\bf n} + \alpha {\bf 1}_i)^{(0)}}$ is $\ket{{\bf n}^{(0)}}$ with $n_i \to n_i + \alpha$. Since every term of Eqs.~\eqref{eq:H1}--\eqref{eq:H2} involves at most three distinct modes, $\bra{{\bf n}^{(0)}} \hat H \ket{({\bf n} + {\bm \delta})^{(0)}}$ vanishes unless ${\bm \delta}$ changes at most three modes. Let $a<b<c$ be the modes changed by ${\bm \delta}$, with shifts $\delta_a$, $\delta_b$, $\delta_c$, and let $\braket{Q_a^p} \equiv \bra{n_a} \hat{Q}_a^p \ket{n_a+\delta_a}$ denote the one-mode integral of a changed mode; every unchanged mode contributes the overlap $\braket{n_i|n_i}=1$. The matrix elements of the cubic perturbation between $\ket{{\bf n}^{(0)}}$ and a state differing from it in one, two, or three modes are then
\begin{widetext}
\begin{align}
\bra{{\bf n}^{(0)}} \hat{H}^{(1)} \ket{({\bf n} + \delta_a {\bf 1}_a)^{(0)}}
 &= \frac{\Phi_{aaa}}{6} \braket{Q_a^3} + S_a \braket{Q_a} \; , \label{eq:H1one}\\
\bra{{\bf n}^{(0)}} \hat{H}^{(1)} \ket{({\bf n} + \delta_a {\bf 1}_a + \delta_b {\bf 1}_b)^{(0)}}
 &= \frac{\Phi_{aab}}{2} \braket{Q_a^2} \braket{Q_b} + \frac{\Phi_{bba}}{2} \braket{Q_b^2} \braket{Q_a} \; , \label{eq:H1two}\\
\bra{{\bf n}^{(0)}} \hat{H}^{(1)} \ket{({\bf n} + \delta_a {\bf 1}_a + \delta_b {\bf 1}_b + \delta_c {\bf 1}_c)^{(0)}}
 &= \Phi_{abc}\braket{Q_a}\braket{Q_b}\braket{Q_c} \; , \label{eq:H1three}
\end{align}
\end{widetext}
while \(\bra{{\bf n}^{(0)}}\hat H^{(1)}\ket{{\bf n}^{(0)}}=0\). Each one-mode integral is nonzero only for the shifts allowed by Eq.~\eqref{eq:HO} below, so that, e.g., the \(\Phi_{aaa}\) term of Eq.~\eqref{eq:H1one} contributes for \(\delta_a=\pm1,\pm3\) and the \(S_a\) term only for \(\delta_a=\pm1\). Here,
\begin{equation}
S_i = \sum_{j\neq i}\frac{\Phi_{jji}}{2}\,\bra{n_j}\hat Q_j^2\ket{n_j} \label{eq:Si}
\end{equation}
is the spectator sum: the \(\Phi_{jji}\hat Q_j^2\hat Q_i\) terms in which mode \(j\) is left unchanged act on mode \(i\) as an effective linear force, proportional to the mean \(\langle\hat Q_j^2\rangle\) of the other modes in \(\ket{{\bf n}^{(0)}}\). It reaches the same states \(\ket{({\bf n}\pm{\bf 1}_i)^{(0)}}\) as \(\Phi_{iii}\) and is the only case in which different terms of \(\hat H^{(1)}\) couple \(\ket{{\bf n}^{(0)}}\) to the same state; the two are summed before the matrix element is used. 

Similarly, the non-vanishing off-diagonal matrix elements of the quartic perturbation $\hat{H}^{(2)}$ between $\ket{{\bf n}^{(0)}}$ and states differing in one, two, or three modes ($a<b<c$) are
\begin{widetext}
\begin{align}
\bra{{\bf n}^{(0)}} \hat{H}^{(2)} \ket{({\bf n} + \delta_a {\bf 1}_a)^{(0)}}
 &= \frac{\Phi_{aaaa}}{24} \braket{Q_a^4} + S_a^{(2)} \braket{Q_a^2} \; , \label{eq:H2one}\\
\bra{{\bf n}^{(0)}} \hat{H}^{(2)} \ket{({\bf n} + \delta_a {\bf 1}_a + \delta_b {\bf 1}_b)^{(0)}}
 &= \frac{\Phi_{aaab}}{6} \braket{Q_a^3} \braket{Q_b} + \frac{\Phi_{abbb}}{6} \braket{Q_a} \braket{Q_b^3} + \frac{\Phi_{aabb}}{4} \braket{Q_a^2} \braket{Q_b^2} + S_{ab}^{(2)} \braket{Q_a} \braket{Q_b} \; , \label{eq:H2two}\\
\bra{{\bf n}^{(0)}} \hat{H}^{(2)} \ket{({\bf n} + \delta_a {\bf 1}_a + \delta_b {\bf 1}_b + \delta_c {\bf 1}_c)^{(0)}}
 &= \frac{\Phi_{aabc}}{2} \braket{Q_a^2}\braket{Q_b}\braket{Q_c} + \frac{\Phi_{abbc}}{2} \braket{Q_a}\braket{Q_b^2}\braket{Q_c} + \frac{\Phi_{abcc}}{2} \braket{Q_a}\braket{Q_b}\braket{Q_c^2} \; , \label{eq:H2three}
\end{align}
\end{widetext}
where the one- and two-mode quartic spectator sums are defined as
\begin{align}
S_i^{(2)} &= \sum_{j\neq i}\frac{\Phi_{iijj}}{4}\,\bra{n_j}\hat Q_j^2\ket{n_j} \\
\label{eq:Si2}
S_{ij}^{(2)} &= \sum_{k\neq i,j}\frac{\Phi_{ijkk}}{2}\,\bra{n_k}\hat Q_k^2\ket{n_k} \; , 
\end{align}
and the diagonal element $\bra{{\bf n}^{(0)}}\hat{H}^{(2)}\ket{{\bf n}^{(0)}}$ yields the quartic contribution $E^{\mathrm{quart}}_{{\bf n}}$ to the second-order energy correction below. Note that $\hat{H}^{(2)}$ only couples states with even total occupation shifts ($\delta_a=\pm 2,\pm 4$ in Eq.~\eqref{eq:H2one}, and $\sum_r \delta_r = 0,\pm 2,\pm 4$ in Eqs.~\eqref{eq:H2two}--\eqref{eq:H2three}), whereas $\hat{H}^{(1)}$ connects exclusively to states with odd total shifts.

All matrix elements thus reduce to products of one-mode harmonic-oscillator integrals $\bra{n}\hat Q^p\ket{n'}$, whose explicit analytical expressions are given in Appendix~\ref{app:ho}. Because $\hat Q^p$ changes the occupation number by $p, p-2, \dots$ (with all other matrix elements vanishing) and the integrals are evaluated on the fly, there is no upper limit on the vibrational occupation numbers.

\subsubsection{VPT2 Energies}

Every term of $\hat H^{(1)}$ contains an odd power of at least one coordinate, and diagonal harmonic-oscillator integrals of odd powers vanish, so $E^{(1)}_{{\bf n}} = \bra{{\bf n}^{(0)}}\hat H^{(1)}\ket{{\bf n}^{(0)}}=0$: there is no first-order energy, and the cubic terms enter only at second order. The VPT2 energy of each state is therefore $E_{{\bf n}} = E^{(0)}_{{\bf n}} + E^{(2)}_{{\bf n}}$, where $E^{(2)}_{{\bf n}} = E^{\mathrm{quart}}_{{\bf n}} + E^{\mathrm{cub}}_{{\bf n}}$, as per Eq.~\eqref{eq:RSPT_E2}, collects all anharmonic corrections—first order in the quartic terms and second order in the cubic ones. Both parts contain the self-interaction of each mode (its intrinsic anharmonicity) as well as its couplings to the other modes.

\paragraph{Quartic part.}
Of the terms of $\hat H^{(2)}$, only $\hat Q_i^4$ and $\hat Q_i^2\hat Q_j^2$ have even powers of every coordinate, giving
\begin{align}
\label{eq:Equart}
E^{\mathrm{quart}}_{{\bf n}} &= \sum_i\frac{\Phi_{iiii}}{16\,\omega_i^2}\left[\left(n_i+\tfrac12\right)^2+\tfrac14\right] \nonumber \\
 &+ \sum_{i<j}\frac{\Phi_{iijj}}{4\,\omega_i\omega_j}\left(n_i+\tfrac12\right)\left(n_j+\tfrac12\right) \; .
\end{align}
The first sum is the intrinsic quartic anharmonicity of each mode, the second the quartic coupling of each pair of modes.

\paragraph{Cubic part.}
A cubic term changes at most three modes, by an odd total number of quanta. The states \(\ket{{\bf m}^{(0)}}=\ket{({\bf n}+\bm\delta)^{(0)}}\) coupled to \(\ket{{\bf n}^{(0)}}\) therefore fall into the three classes of Table~\ref{tab:classes}, which are generated directly from \(\ket{{\bf n}^{(0)}}\). The energy denominator of each depends only on the shift, \(E^{(0)}_{{\bf n}}-E^{(0)}_{{\bf n}+\bm\delta} = -\sum_i\delta_i\omega_i\). Writing the sum over \({\bf m}\) in Eq.~\eqref{eq:RSPT_E2} one term per force constant, with the sums over the shifts explicit, gives
\begin{widetext}
\begin{align}
E^{\mathrm{cub}}_{{\bf n}}
 &= \sum_i \sum_{\alpha\in\{\pm1,\pm3\}} \frac{1}{-\alpha\,\omega_i}
 \left| \frac{\Phi_{iii}}{6}\bra{n_i}\hat Q_i^3\ket{n_i+\alpha} + S_i\bra{n_i}\hat Q_i\ket{n_i+\alpha}\right|^2 \nonumber\\
 &\quad + \sum_{i<j}\Bigg[ \left(\frac{\Phi_{iij}}{2}\right)^2 \sum_{\alpha\in\{\pm2\}}\sum_{\beta\in\{\pm1\}}
 \frac{\left|\bra{n_i}\hat Q_i^2\ket{n_i+\alpha}\right|^2 \left|\bra{n_j}\hat Q_j\ket{n_j+\beta}\right|^2}{-(\alpha\omega_i+\beta\omega_j)} \nonumber\\
 &\qquad\qquad + \left(\frac{\Phi_{ijj}}{2}\right)^2 \sum_{\alpha\in\{\pm1\}}\sum_{\beta\in\{\pm2\}}
 \frac{\left|\bra{n_i}\hat Q_i\ket{n_i+\alpha}\right|^2 \left|\bra{n_j}\hat Q_j^2\ket{n_j+\beta}\right|^2}{-(\alpha\omega_i+\beta\omega_j)}\Bigg] \label{eq:Ecub}\\
 &\quad + \sum_{i<j<k}\Phi_{ijk}^2 \sum_{\alpha,\beta,\gamma\in\{\pm1\}}
 \frac{\left|\bra{n_i}\hat Q_i\ket{n_i+\alpha}\right|^2\left|\bra{n_j}\hat Q_j\ket{n_j+\beta}\right|^2\left|\bra{n_k}\hat Q_k\ket{n_k+\gamma}\right|^2}{-(\alpha\omega_i+\beta\omega_j+\gamma\omega_k)}, \nonumber
\end{align}
\end{widetext}
with \(S_i\) from Eq.~\eqref{eq:Si}. The four lines map one-to-one onto the classes of Table~\ref{tab:classes}. Two features distinguish Eq.~\eqref{eq:Ecub} from a term-by-term transcription of \(\hat H^{(1)}\):
\begin{itemize}
\item Each final state \(\ket{({\bf n}+\bm\delta)^{(0)}}\) enters with its own squared matrix element and its own denominator, so the sums over the shifts stand outside the squares.
\item In the \(\Phi_{jji}\hat Q_j^2\hat Q_i\) terms, the part with mode \(j\) unchanged couples \(\ket{{\bf n}^{(0)}}\) to the same states \(\ket{({\bf n}\pm{\bf 1}_i)^{(0)}}\) as \(\Phi_{iii}\). It is added to the \(\Phi_{iii}\) matrix element before squaring, through \(S_i\), giving the first line; the parts with \(\delta_j=\pm2\) give the second and third lines (the two orderings of each pair).
\end{itemize}
The first line therefore contains the intrinsic cubic anharmonicity of each mode together with the spectator force; the remaining lines are the two- and three-mode couplings. The denominators \(2\omega_a\pm\omega_b\) and \(\pm\omega_a\pm\omega_b\pm\omega_c\) are where Fermi resonances appear. Equation~\eqref{eq:Ecub} contains every intermediate state allowed by \(\hat H^{(1)}\), so the result is exact within VPT2 and involves no truncation of the intermediate space; the cost per state scales as \(M^3\), dominated by the three-mode class, and memory does not depend on the number of states.

In our implementation, the second-order energy correction $E^{(2)}_{{\bf n}}$ is evaluated directly via the configuration-space sums of Eqs.~\eqref{eq:Equart} and~\eqref{eq:Ecub}, which avoids precomputing and storing the full matrix of anharmonicity constants while naturally accommodating arbitrary vibrational excitations. For completeness and direct comparison with standard formulations in the literature,\cite{wilson1955molecular,barone2005anharmonic} carrying out the sums over the shifts in Eq.~\eqref{eq:Ecub} and combining $E^{\mathrm{cub}}_{{\bf n}}$ with $E^{\mathrm{quart}}_{{\bf n}}$ yields the familiar Dunham-like quadratic expansion in the vibrational quantum numbers,
\begin{equation}
E_{{\bf n}} = G_0 + \sum_i \omega_i \left(n_i + \tfrac{1}{2}\right) + \sum_{i \le j} \chi_{ij} \left(n_i + \tfrac{1}{2}\right)\left(n_j + \tfrac{1}{2}\right) \; ,
\end{equation}
where $G_0$ is the anharmonic zero-point shift and $\chi_{ij}$ are the anharmonicity constants, whose explicit closed-form expressions in terms of the cubic and quartic force constants are reported in Appendix~\ref{app:chi}.

\begin{table}[b!]
\caption{States \(\ket{({\bf n}+\bm\delta)^{(0)}}\) coupled to \(\ket{{\bf n}^{(0)}}\) by the cubic perturbation, with the force constants that couple them and their number. The one-mode class also carries the spectator sum \(S_a\). The two-mode class runs over ordered pairs \(a\neq b\); states with negative occupations do not occur.}
\label{tab:classes}
\vspace{7pt}
\begin{ruledtabular}
\begin{tabular}{lccc}
Class & Shift \(\bm\delta\) & \(\Phi\) & States\\
\hline
one mode & \(\delta_a=\pm1,\pm3\) & \(\Phi_{aaa}\) & \(4M\)\\
two modes & \(\delta_a=\pm2,\ \delta_b=\pm1\) & \(\Phi_{aab}\) & \(4M(M-1)\)\\
three modes & \(\delta_a,\delta_b,\delta_c=\pm1\) & \(\Phi_{abc}\) & \(8\binom{M}{3}\)\\
\end{tabular}
\end{ruledtabular}
\end{table}

\subsubsection{VPT2 Perturbed States}

Applying the same decomposition by coupled state classes (Table~\ref{tab:classes}) directly to Eq.~\eqref{eq:RSPT_n1} yields the explicit first-order state correction $\ket{{\bf n}^{(1)}}$ used in our implementation:
\begin{widetext}
\begin{align}
\ket{{\bf n}^{(1)}} = &\sum_i\sum_{\alpha\in\{\pm1,\pm3\}}
 \frac{\frac{\Phi_{iii}}{6}\bra{n_i}\hat Q_i^3\ket{n_i+\alpha} + S_i\bra{n_i}\hat Q_i\ket{n_i+\alpha}}{-\alpha\,\omega_i}\,\ket{({\bf n}+\alpha{\bf 1}_i)^{(0)}} \nonumber\\
  + &\sum_{i<j}\Bigg[\frac{\Phi_{iij}}{2}\sum_{\alpha\in\{\pm2\}}\sum_{\beta\in\{\pm1\}}
 \frac{\bra{n_i}\hat Q_i^2\ket{n_i+\alpha}\bra{n_j}\hat Q_j\ket{n_j+\beta}}{-(\alpha\omega_i+\beta\omega_j)}\ket{({\bf n}+\alpha{\bf 1}_i+\beta{\bf 1}_j)^{(0)}} \nonumber\\
 &\qquad + \frac{\Phi_{ijj}}{2}\sum_{\alpha\in\{\pm1\}}\sum_{\beta\in\{\pm2\}}
 \frac{\bra{n_i}\hat Q_i\ket{n_i+\alpha}\bra{n_j}\hat Q_j^2\ket{n_j+\beta}}{-(\alpha\omega_i+\beta\omega_j)}\ket{({\bf n}+\alpha{\bf 1}_i+\beta{\bf 1}_j)^{(0)}}\Bigg]  \nonumber \\
  + &\sum_{i<j<k}\Phi_{ijk}\sum_{\alpha,\beta,\gamma\in\{\pm1\}}
 \frac{\bra{n_i}\hat Q_i\ket{n_i+\alpha}\bra{n_j}\hat Q_j\ket{n_j+\beta}\bra{n_k}\hat Q_k\ket{n_k+\gamma}}{-(\alpha\omega_i+\beta\omega_j+\gamma\omega_k)}  \times\ket{({\bf n}+\alpha{\bf 1}_i+\beta{\bf 1}_j+\gamma{\bf 1}_k)^{(0)}} \; . \label{eq:n1}
\end{align}
\end{widetext}
The expansion coefficients are simply the matrix elements of Eq.~\eqref{eq:Ecub} prior to squaring, each divided by its corresponding harmonic energy denominator, with the $\Phi_{iii}$ and spectator terms grouped together in the first line because they couple $\ket{{\bf n}^{(0)}}$ to the same states (the spectator term contributing only for $\alpha=\pm1$). Because every state in Eq.~\eqref{eq:n1} is distinct, the expansion contains at most $4M+4M(M-1)+8\binom{M}{3}$ terms (Table~\ref{tab:classes}), and projecting onto $\bra{{\bf n}^{(0)}}\hat H^{(1)}$ recovers the cubic energy dressing, $E^{\mathrm{cub}}_{{\bf n}}=\bra{{\bf n}^{(0)}}\hat H^{(1)}\ket{{\bf n}^{(1)}}$. In our implementation, the list of coupled states $\ket{({\bf n}+\bm\delta)^{(0)}}$ is generated once alongside their matrix elements and denominators, allowing both $\ket{{\bf n}^{(1)}}$ and $E^{\mathrm{cub}}_{{\bf n}}$ to be evaluated simultaneously.

Similarly, from Eq.~\eqref{eq:RSPT_n2}, the second-order state correction splits into a direct quartic contribution and an iterated cubic contribution, $\ket{{\bf n}^{(2)}} = \ket{{\bf n}^{(2),\mathrm{quart}}} + \ket{{\bf n}^{(2),\mathrm{cub}}}$. Using the off-diagonal matrix elements of $\hat{H}^{(2)}$ [Eqs.~\eqref{eq:H2one}--\eqref{eq:H2three}], the quartic part reads
\begin{widetext}
\begin{align}
\ket{{\bf n}^{(2),\mathrm{quart}}} = &\sum_i\sum_{\alpha\in\{\pm2,\pm4\}}
 \frac{\frac{\Phi_{iiii}}{24}\bra{n_i}\hat Q_i^4\ket{n_i+\alpha} + S_i^{(2)}\bra{n_i}\hat Q_i^2\ket{n_i+\alpha}}{-\alpha\,\omega_i}\,\ket{({\bf n}+\alpha{\bf 1}_i)^{(0)}} \nonumber\\
  + &\sum_{i<j}\Bigg[
 \sum_{\alpha,\beta\in\{\pm1\}} \frac{1}{-(\alpha\omega_i+\beta\omega_j)} \bigg( \frac{\Phi_{iiij}}{6}\bra{n_i}\hat Q_i^3\ket{n_i+\alpha}\bra{n_j}\hat Q_j\ket{n_j+\beta} \nonumber\\
 &\qquad + \frac{\Phi_{ijjj}}{6}\bra{n_i}\hat Q_i\ket{n_i+\alpha}\bra{n_j}\hat Q_j^3\ket{n_j+\beta} + S_{ij}^{(2)}\bra{n_i}\hat Q_i\ket{n_i+\alpha}\bra{n_j}\hat Q_j\ket{n_j+\beta} \bigg) \ket{({\bf n}+\alpha{\bf 1}_i+\beta{\bf 1}_j)^{(0)}} \nonumber\\
 &\qquad + \frac{\Phi_{iiij}}{6}\sum_{\alpha\in\{\pm3\}}\sum_{\beta\in\{\pm1\}}
 \frac{\bra{n_i}\hat Q_i^3\ket{n_i+\alpha}\bra{n_j}\hat Q_j\ket{n_j+\beta}}{-(\alpha\omega_i+\beta\omega_j)}\,\ket{({\bf n}+\alpha{\bf 1}_i+\beta{\bf 1}_j)^{(0)}} \nonumber\\
 &\qquad + \frac{\Phi_{ijjj}}{6}\sum_{\alpha\in\{\pm1\}}\sum_{\beta\in\{\pm3\}}
 \frac{\bra{n_i}\hat Q_i\ket{n_i+\alpha}\bra{n_j}\hat Q_j^3\ket{n_j+\beta}}{-(\alpha\omega_i+\beta\omega_j)}\,\ket{({\bf n}+\alpha{\bf 1}_i+\beta{\bf 1}_j)^{(0)}} \label{eq:n2quart}\\
 &\qquad + \frac{\Phi_{iijj}}{4}\sum_{\alpha\in\{\pm2\}}\sum_{\beta\in\{\pm2\}}
 \frac{\bra{n_i}\hat Q_i^2\ket{n_i+\alpha}\bra{n_j}\hat Q_j^2\ket{n_j+\beta}}{-(\alpha\omega_i+\beta\omega_j)}\,\ket{({\bf n}+\alpha{\bf 1}_i+\beta{\bf 1}_j)^{(0)}}\Bigg] \nonumber\\
  + &\sum_{i<j<k}\Bigg[
 \frac{\Phi_{iijk}}{2}\sum_{\alpha\in\{\pm2\}}\sum_{\beta,\gamma\in\{\pm1\}}
 \frac{\bra{n_i}\hat Q_i^2\ket{n_i+\alpha}\bra{n_j}\hat Q_j\ket{n_j+\beta}\bra{n_k}\hat Q_k\ket{n_k+\gamma}}{-(\alpha\omega_i+\beta\omega_j+\gamma\omega_k)}\,\ket{({\bf n}+\alpha{\bf 1}_i+\beta{\bf 1}_j+\gamma{\bf 1}_k)^{(0)}} \nonumber\\
 &\qquad + \frac{\Phi_{ijjk}}{2}\sum_{\beta\in\{\pm2\}}\sum_{\alpha,\gamma\in\{\pm1\}}
 \frac{\bra{n_i}\hat Q_i\ket{n_i+\alpha}\bra{n_j}\hat Q_j^2\ket{n_j+\beta}\bra{n_k}\hat Q_k\ket{n_k+\gamma}}{-(\alpha\omega_i+\beta\omega_j+\gamma\omega_k)}\,\ket{({\bf n}+\alpha{\bf 1}_i+\beta{\bf 1}_j+\gamma{\bf 1}_k)^{(0)}} \nonumber\\
 &\qquad + \frac{\Phi_{ijkk}}{2}\sum_{\gamma\in\{\pm2\}}\sum_{\alpha,\beta\in\{\pm1\}}
 \frac{\bra{n_i}\hat Q_i\ket{n_i+\alpha}\bra{n_j}\hat Q_j\ket{n_j+\beta}\bra{n_k}\hat Q_k^2\ket{n_k+\gamma}}{-(\alpha\omega_i+\beta\omega_j+\gamma\omega_k)}\,\ket{({\bf n}+\alpha{\bf 1}_i+\beta{\bf 1}_j+\gamma{\bf 1}_k)^{(0)}}\Bigg] \; , \nonumber
\end{align}
\end{widetext}
where every term corresponds to a distinct configuration (at most $4M + 8M(M-1) + 24\binom{M}{3}$ states) and the $\Phi_{iiij}$, $\Phi_{ijjj}$, and $S_{ij}^{(2)}$ contributions are grouped together for $\alpha,\beta\in\{\pm1\}$ because they reach the same states. Substituting Eq.~\eqref{eq:RSPT_n1} into the second term of Eq.~\eqref{eq:RSPT_n2} expresses the iterated cubic part directly in terms of $\ket{{\bf n}^{(1)}}$:
\begin{equation}
\label{eq:n2cub}
\ket{{\bf n}^{(2),\mathrm{cub}}} = \sum_{\bf m}{}^{'} \frac{\braket{{\bf m}^{(0)} | \hat{H}^{(1)} | {\bf n}^{(1)}}}{E^{(0)}_{\bf n} - E^{(0)}_{\bf m}} \ket{{\bf m}^{(0)}} \; .
\end{equation}
Equations~\eqref{eq:n2quart}--\eqref{eq:n2cub} define the complete second-order correction, but $\ket{{\bf n}^{(2)}}$ is never constructed in full. In this work it enters the observables only through transition dipole matrix elements, in which the linear dipole operator selects the components of \(\mathinner{|\mathbf{n}^{(2)}\rangle }\) on the few configurations that differ by a single quantum from the other state of the transition (Sec.~\ref{sec:intensities}). Only these components are evaluated, directly from Eqs.~\eqref{eq:RSPT_n2} and \eqref{eq:n2cub}, as detailed in Sec.~\ref{sec:intensities}; the memory requirement therefore remains that of the list of coupled states of Table~\ref{tab:classes}.

\subsubsection{Resonances: Deperturbation and Quasi-Degenerate Treatment} 
\label{sec:resonances}

Every perturbative correction of Eqs.~\eqref{eq:RSPT_E2}--\eqref{eq:RSPT_n2} is a sum of coefficients of the form $h/\Delta E$, where \(\Delta E = E^{(0)}_{\bf n}-E^{(0)}_{\bf m}\) is the harmonic energy difference between the reference configuration \(\mathinner{|\mathbf{n}^{(0)}\rangle }\) and a coupled configuration \(\mathinner{|\mathbf{m}^{(0)}\rangle }\), and $h$ is the corresponding coupling matrix element. Three kinds of coefficients occur. At first order, \(h=\mathinner{\langle \mathbf{m}^{(0)}|{}\hat{H}^{(1)}|{}\mathbf{n}^{(0)}\rangle }\), which defines the expansion coefficients
\begin{equation} c^{(1)}_{\bf n}({\bf m}) = \frac{\braket{{\bf m}^{(0)}\vert{}\hat H^{(1)}\vert{}{\bf n}^{(0)}}}{E^{(0)}_{\bf n}-E^{(0)}_{\bf m}} \label{eq:c1} \end{equation}
of \(\mathinner{|\mathbf{n}^{(1)}\rangle }\) in Eq.~\eqref{eq:RSPT_n1}, and their products with the numerators give \(E_{\mathbf{n}}^{\mathrm{cub}}\) in Eq.~\eqref{eq:Ecub}. At second order, the numerator of each component of \(\mathinner{|\mathbf{n}^{(2)}\rangle }\) is split into its quartic piece, \(h=\mathinner{\langle \mathbf{m}^{(0)}|{}\hat{H}^{(2)}|{}\mathbf{n}^{(0)}\rangle }\), and its iterated cubic pieces, \(h=\mathinner{\langle \mathbf{m}^{(0)}|{}\hat{H}^{(1)}|{}\mathbf{l}^{(0)}\rangle }\,c_{\mathbf{n}}^{(1)}(\mathbf{l})\), one for each intermediate configuration \(\mathinner{|\mathbf{l}^{(0)}\rangle }\) of \(\mathinner{|\mathbf{n}^{(1)}\rangle }\).
A coupling coefficient is identified as resonant when the two configurations are close in energy and, simultaneously, the induced mixing is non-negligible, i.e., when
\begin{equation}  \vert{}\Delta E\vert{} < \Delta E_{\rm res} \label{eq:res_dE} \end{equation} and \begin{equation} \left\vert{}\frac{h}{\Delta E}\right\vert{} \geq \kappa_{\rm res} \; , \label{eq:res_c} \end{equation}
where \(\Delta E_{\rm res}\) and \(\kappa _{\mathrm{res}}\) are user-defined thresholds. Exactly degenerate configurations ($\Delta E=0$), such as those connected by shifts within sets of symmetry-degenerate modes, always satisfy both conditions and are therefore excluded from the perturbative sums, consistently with the primed sums of Eqs.~\eqref{eq:RSPT_E2}--\eqref{eq:RSPT_n2}. Because the energy difference depends only on the shift, \(\Delta E = -\sum_i \delta_i \omega_i\), and the test is applied to every coefficient irrespective of the class of the shift, the same criterion identifies Fermi resonances in the odd shifts of the first-order corrections [e.g., \(\bm{\delta }=(+2,-1)\) or (+1,+1,-1)] as well as 1:1 and Darling--Dennison near-degeneracies in the even shifts of the second-order ones [e.g., \(\bm{\delta }=(+1,-1)\) or (+2,-2)]. Equation~\eqref{eq:res_c} measures the perturbative mixing strength, ensuring that near-degenerate couplings that are weak enough to be treated perturbatively are retained.
Depending on how the resonant couplings flagged by Eqs.~\eqref{eq:res_dE}--\eqref{eq:res_c} are handled, two complementary schemes are defined:

\paragraph{Deperturbed VPT2 (DVPT2).} In the DVPT2 scheme,\cite{barone2005anharmonic,bloino2012second,mendolicchio2021general} resonant coefficients are simply discarded from the perturbative sums rather than treated variationally. Specifically, a first-order coupling identified as resonant is removed simultaneously from \(E_{\mathbf{n}}^{\mathrm{cub}}\) and from \(\mathinner{|\mathbf{n}^{(1)}\rangle }\), preserving the identity \(E_{\mathbf{n}}^{\mathrm{cub}}=\mathinner{\langle \mathbf{n}^{(0)}|{}\hat{H}^{(1)}|{}\mathbf{n}^{(1)}\rangle }\) and ensuring that the corresponding configuration also drops out as an intermediate state in the iterated cubic terms. Second-order pieces are tested individually, so that a component of \(\mathinner{|\mathbf{n}^{(2)}\rangle }\) retains its non-resonant quartic and iterated cubic contributions whenever one of its pieces is removed. Because the couplings $h$ depend on the vibrational occupation numbers, the screening is performed separately for each state, and all DVPT2 energies are evaluated directly in configuration space from Eqs.~\eqref{eq:Equart} and \eqref{eq:Ecub}. Unfiltered VPT2 is recovered in the limit where no coefficient satisfies Eqs.~\eqref{eq:res_dE}--\eqref{eq:res_c}.

\paragraph{Quasi-Degenerate VPT2 (VQDPT2).} When strong Fermi, Darling--Dennison, or symmetry-induced degeneracies cause significant state mixing and intensity redistribution, the discarded resonant interactions can be restored variationally within a second-order vibrational quasi-degenerate perturbation theory framework (VQDPT2, closely related to generalized VPT2).\cite{bloino2012second,yagi2012vibrational,mendolicchio2021general, mitoli2025anharmonicity} Starting from the target set of unperturbed states, all configurations linked by resonant couplings satisfying Eqs.~\eqref{eq:res_dE}--\eqref{eq:res_c} (including exact symmetry degeneracies \(\Delta E = 0\)) are grouped into mutually decoupled quasi-degenerate polyad subspaces \(\mathcal{P}_{\alpha }\). Within each subspace \(\mathcal{P}_{\alpha }\), an effective second-order Hamiltonian matrix \(\tilde{\mathbf{H}}^{\alpha }\) is constructed over the states \(\mathinner{|\mathbf{n}^{(0)}\rangle },\mathinner{|\mathbf{m}^{(0)}\rangle }\in \mathcal{P}_{\alpha }\):
\begin{align} 
\tilde{\mathbf{H}}^\alpha_{{\bf n},{\bf n}} &= E^{(0)}_{\bf n} + E^{(2),\mathrm{de}}_{\bf n} \; , \nonumber \\ 
\tilde{\mathbf{H}}^\alpha_{{\bf n},{\bf m}} &= \braket{{\bf n}^{(0)}\vert{}\hat{H}^{(1)} + \hat{H}^{(2)}\vert{}{\bf m}^{(0)}} + W^{(2),\mathrm{de}}_{{\bf n},{\bf m}} \quad ({\bf n}\neq{\bf m}) \; , \nonumber
\end{align}
where \(E_{\mathbf{n}}^{(2),\mathrm{de}}\) is the deperturbed second-order energy obtained from Eqs.~\eqref{eq:Equart}--\eqref{eq:Ecub} after excluding all internal couplings within \(\mathcal{P}_{\alpha }\) (as well as any external resonances), the direct off-diagonal term restores the first-order cubic (\(\hat{H}^{(1)}\)) and quartic (\(\hat{H}^{(2)}\)) interactions between \(\mathinner{|\mathbf{n}^{(0)}\rangle }\) and \(\mathinner{|\mathbf{m}^{(0)}\rangle }\), and
\begin{widetext}
\begin{equation} W^{(2),\mathrm{de}}_{{\bf n},{\bf m}} = \frac{1}{2}\sum_{{\bf l}\notin\mathcal{P}_\alpha}{}^{'} \braket{{\bf n}^{(0)}\vert{}\hat{H}^{(1)}\vert{}{\bf l}^{(0)}}\braket{{\bf l}^{(0)}\vert{}\hat{H}^{(1)}\vert{}{\bf m}^{(0)}} \left(\frac{1}{E^{(0)}_{\bf n}-E^{(0)}_{\bf l}} + \frac{1}{E^{(0)}_{\bf m}-E^{(0)}_{\bf l}}\right) \label{eq:W2_vqdpt2} 
\end{equation}
\end{widetext}
accounts for second-order indirect cubic couplings mediated by non-resonant intermediate states \(\mathinner{|\mathbf{l}^{(0)}\rangle }\notin \mathcal{P}_{\alpha }\) (capturing, in particular, indirect Darling--Dennison interactions). Diagonalizing \(\tilde{\mathbf{H}}^{\alpha }\) yields the mixed variational--perturbative eigenvalues \(\tilde{E}_{s}\) and eigenstates \(\mathinner{|\tilde{\Psi }_{s}\rangle }=\sum _{\mathbf{n}\in \mathcal{P}_{\alpha }}U_{\mathbf{n},s}\mathinner{|\mathbf{n}_{\mathrm{de}}\rangle }\), where each deperturbed basis state
\begin{equation} 
\ket{{\bf n}_{\mathrm{de}}} = \left(1 - \frac{1}{2}\mathcal{N}_{{\bf n},\mathrm{de}}\right)\ket{{\bf n}^{(0)}} + \ket{{\bf n}^{(1)}_{\mathrm{de}}} + \ket{{\bf n}^{(2)}_{\mathrm{de}}} \label{eq:n_de} 
\end{equation}
is the normalized DVPT2 state of \ Eqs.~\eqref{eq:RSPT_n1}--\eqref{eq:RSPT_n2}, dressed exclusively by external non-resonant configurations (\(\mathinner{|\mathbf{m}^{(0)}\rangle },\mathinner{|\mathbf{l}^{(0)}\rangle }\notin \mathcal{P}_{\alpha }\)) so that internal couplings within \(\mathcal{P}_{\alpha }\) are never double-counted, and with \(\mathcal{N}_{\mathbf{n},\mathrm{de}}=\mathinner{\langle \mathbf{n}_{\mathrm{de}}^{(1)}|{}\mathbf{n}_{\mathrm{de}}^{(1)}\rangle }\).

\subsection{IR Intensities} 
\label{sec:intensities}

In this section, we formulate the evaluation of anharmonic infrared intensities within the deperturbed DVPT2 framework; in the variational VQDPT2 extension, transition moments between polyad eigenstates follow directly as linear combinations of these deperturbed amplitudes weighted by the eigenvectors \(\mathbf{U}\) of \(\tilde{\mathbf{H}}^{\alpha }\). 
In the electric-dipole approximation and at zero temperature (T \(= 0\text{ K},\) where only the vibrational ground state \(\mathinner{|\mathbf{0}\rangle }\) is thermally populated), the integrated infrared absorption intensity \(I_{\mathbf{0}\rightarrow \mathbf{f}}\) of a transition from \(\mathinner{|\mathbf{0}\rangle }\) to an excited vibrational state \(\mathinner{|\mathbf{f}\rangle }\) is proportional to the product of the transition frequency and the squared transition dipole matrix element,
\begin{equation} \label{eq:ir_int} I_{{\bf 0}\to{\bf f}} \propto \omega_{{\bf f}} \, \bigl\vert{} \bra{{\bf 0}} \hat{\boldsymbol{\mu}} \ket{{\bf f}} \bigr\vert{}^2 \; , \end{equation}
where \(\omega_{{\bf f}} = E_{{\bf f}} - E_{{\bf 0}}\) is the anharmonic transition frequency and \(\hat{\bm{\mu }}\) is the cell dipole moment operator. In this work, we restrict the dipole operator to its linear (harmonic) term in the $\Gamma$-point normal-mode expansion (the mechanical-anharmonicity-only approximation),
\begin{equation} \label{eq:mu_lin} \hat{\boldsymbol{\mu}} \simeq \hat{\boldsymbol{\mu}}^{(1)} = \sum_{i=1}^{M} \boldsymbol{\mu}_i \, \hat{Q}_i \; , \end{equation}
where $\boldsymbol{\mu}_i = (\partial\boldsymbol{\mu}/\partial Q_i)_{\textup{eq}}$ are the Cartesian normal-mode dipole derivatives obtained directly from the Born effective charge tensors at $\Gamma$. Because \(\hat{Q}_{i}\) obeys the harmonic selection rule \(\Delta n_i = \pm 1\) [Eq.~\eqref{eq:HO}], \(\hat{\bm{\mu }}^{(1)}\) connects unperturbed configurations differing by a single vibrational quantum.

Expanding the normalized perturbed states to second order,
$\ket{{\bf n}} = \left(1 - \frac{\lambda^2}{2}\mathcal{N}_{\bf n}\right)\ket{{\bf n}^{(0)}} + \lambda\ket{{\bf n}^{(1)}} + \lambda^2\ket{{\bf n}^{(2)}} + \mathcal{O}(\lambda^3)$, with $\mathcal{N}_{\bf n}=\braket{{\bf n}^{(1)}|{\bf n}^{(1)}}$, the transition dipole is expanded through $\mathcal{O}(\lambda^2)$ as
\begin{widetext}
\begin{align}
\bra{{\bf 0}} \hat{\boldsymbol{\mu}}^{(1)} \ket{{\bf f}} &= \left(1 - \tfrac{1}{2}\mathcal{N}_{\bf 0} - \tfrac{1}{2}\mathcal{N}_{\bf f}\right)\bra{{\bf 0}^{(0)}} \hat{\boldsymbol{\mu}}^{(1)} \ket{{\bf f}^{(0)}}
+ \bra{{\bf 0}^{(1)}} \hat{\boldsymbol{\mu}}^{(1)} \ket{{\bf f}^{(0)}}
+ \bra{{\bf 0}^{(0)}} \hat{\boldsymbol{\mu}}^{(1)} \ket{{\bf f}^{(1)}} \nonumber \\
&\quad + \bra{{\bf 0}^{(2)}} \hat{\boldsymbol{\mu}}^{(1)} \ket{{\bf f}^{(0)}}
+ \bra{{\bf 0}^{(0)}} \hat{\boldsymbol{\mu}}^{(1)} \ket{{\bf f}^{(2)}}
+ \bra{{\bf 0}^{(1)}} \hat{\boldsymbol{\mu}}^{(1)} \ket{{\bf f}^{(1)}} \; ,
\label{eq:dip_full}
\end{align}
\end{widetext}
and the intensity of Eq.~\eqref{eq:ir_int} is obtained by squaring this amplitude, with the anharmonic transition frequency $\omega_{\bf f}$, without truncating the square. All six contributions are evaluated for every transition. Because $\ket{{\bf n}^{(1)}}$ contains only configurations with an odd total shift with respect to $\ket{{\bf n}^{(0)}}$, and $\ket{{\bf n}^{(2)}}$ only configurations with an even one, while $\hat{\boldsymbol{\mu}}^{(1)}$ changes the total number of quanta by one, several contributions vanish identically, and Eq.~\eqref{eq:dip_full} reduces, for the classes of transitions of interest, to:
\paragraph{Fundamentals} ($\ket{{\bf f}^{(0)}} = \ket{{\bf 1}_i^{(0)}}$):
\begin{widetext}
\begin{align}
\bra{{\bf 0}} \hat{\boldsymbol{\mu}}^{(1)} \ket{{\bf 1}_i} &= 
\left(1 - \frac{1}{2}\mathcal{N}_{\bf 0} - \frac{1}{2}\mathcal{N}_{{\bf 1}_i}\right)
\bra{{\bf 0}^{(0)}} \hat{\boldsymbol{\mu}}^{(1)} \ket{{\bf 1}_i^{(0)}} \nonumber \\
&+ \bra{{\bf 0}^{(1)}} \hat{\boldsymbol{\mu}}^{(1)} \ket{{\bf 1}_i^{(1)}} 
+ \bra{{\bf 0}^{(2)}} \hat{\boldsymbol{\mu}}^{(1)} \ket{{\bf 1}_i^{(0)}} 
+ \bra{{\bf 0}^{(0)}} \hat{\boldsymbol{\mu}}^{(1)} \ket{{\bf 1}_i^{(2)}} \; , \label{eq:1quanta_dip}
\end{align}
\end{widetext}
which accounts for anharmonic intensity redistribution among fundamentals via second-order state mixing and wavefunction normalization.

\paragraph{Two-quantum overtones and combinations} ($\ket{{\bf f}^{(0)}} \in \{\ket{{\bf 2}_i^{(0)}}, \ket{{\bf 1}_i^{(0)} + {\bf 1}_j^{(0)}}\}$, where $\ket{{\bf 2}_i^{(0)}} \equiv \ket{(2{\bf 1}_i)^{(0)}}$, etc.):
\begin{equation}
\label{eq:2quanta_dip}
\bra{{\bf 0}} \hat{\boldsymbol{\mu}}^{(1)} \ket{{\bf f}} = 
\bra{{\bf 0}^{(1)}} \hat{\boldsymbol{\mu}}^{(1)} \ket{{\bf f}^{(0)}} 
+ \bra{{\bf 0}^{(0)}} \hat{\boldsymbol{\mu}}^{(1)} \ket{{\bf f}^{(1)}} \; ,
\end{equation}
which arises at first order in perturbation theory and is governed by the cubic force constants $\Phi_{ijk}$ in $\hat{H}^{(1)}$.

\paragraph{Three-quantum overtones and combinations} ($\ket{{\bf f}^{(0)}} \in \{\ket{{\bf 3}_i^{(0)}}, \ket{{\bf 2}_i^{(0)} + {\bf 1}_j^{(0)}}, \ket{{\bf 1}_i^{(0)} + {\bf 1}_j^{(0)} + {\bf 1}_k^{(0)}}\}$):
\begin{equation}
\begin{split}
\bra{{\bf 0}} \hat{\boldsymbol{\mu}}^{(1)} \ket{{\bf f}} ={}& 
\bra{{\bf 0}^{(2)}} \hat{\boldsymbol{\mu}}^{(1)} \ket{{\bf f}^{(0)}} 
+ \bra{{\bf 0}^{(1)}} \hat{\boldsymbol{\mu}}^{(1)} \ket{{\bf f}^{(1)}} \\
\label{eq:3quanta_dip}
&+ \bra{{\bf 0}^{(0)}} \hat{\boldsymbol{\mu}}^{(1)} \ket{{\bf f}^{(2)}} \; ,
\end{split}
\end{equation}
where intensity is borrowed from bright one-quantum states $\ket{{\bf 1}_i^{(0)}}$ via $\mathcal{O}(\lambda^2)$ quartic ($\hat{H}^{(2)}$) and iterated cubic ($\hat{H}^{(1)}$) couplings, as illustrated diagrammatically in Figs.~\ref{fig:feynman}(e)--\ref{fig:feynman}(f), see discussion in Section \ref{sec:diagrams}.
Squaring the full amplitude, rather than truncating the square at $\mathcal{O}(\lambda^2)$, is essential for three-quantum transitions, whose leading amplitude is of second order: their intensity $|\bra{{\bf 0}}\hat{\boldsymbol{\mu}}^{(1)}\ket{{\bf f}}|^2$ would be lost in a truncated expansion of the intensity. Resonant coefficients identified according to Sec.~\ref{sec:resonances} are excluded from all contributions. Closed-form expressions for selected transitions, valid in the absence of resonances, are reported in Appendix~\ref{app:intensities}.

\subsubsection{Evaluation of the perturbative contributions}
Since $\hat{\boldsymbol{\mu}}^{(1)}$ connects only configurations differing by one quantum in one mode, each contribution of Eq.~\eqref{eq:dip_full} requires the components of the perturbed states on a small set of configurations, which are generated directly for each transition. For every state entering the transition, the first-order expansion is the list of Table~\ref{tab:classes} with the coefficients of Eq.~\eqref{eq:c1}, from which $\mathcal{N}_{\bf n}=\sum_{\bf m}[c^{(1)}_{\bf n}({\bf m})]^2$ follows directly, the configurations being mutually orthogonal. The first-order contributions are
\begin{widetext}
\begin{equation}
\bra{{\bf 0}^{(1)}} \hat{\boldsymbol{\mu}}^{(1)} \ket{{\bf f}^{(0)}} = \sum_{k=1}^{M}\sum_{\sigma=\pm1} c^{(1)}_{\bf 0}({\bf f}+\sigma{\bf 1}_k)\,\bra{({\bf f}+\sigma{\bf 1}_k)^{(0)}} \hat{\boldsymbol{\mu}}^{(1)} \ket{{\bf f}^{(0)}} \; ,
\label{eq:dip_10}
\end{equation}
\end{widetext}
and analogously for $\bra{{\bf 0}^{(0)}} \hat{\boldsymbol{\mu}}^{(1)} \ket{{\bf f}^{(1)}}$, where only the configurations ${\bf f}\pm{\bf 1}_k$ that belong to the first-order list of $\ket{{\bf 0}}$ contribute. The second-order contributions require the components of $\ket{{\bf 0}^{(2)}}$ on the at most $2M$ configurations ${\bf m}={\bf f}\pm{\bf 1}_k$ only,
\begin{widetext}
\begin{equation}
\bra{{\bf 0}^{(2)}} \hat{\boldsymbol{\mu}}^{(1)} \ket{{\bf f}^{(0)}} = \sum_{k=1}^{M}\sum_{\sigma=\pm1} c^{(2)}_{\bf 0}({\bf f}+\sigma{\bf 1}_k)\,\bra{({\bf f}+\sigma{\bf 1}_k)^{(0)}} \hat{\boldsymbol{\mu}}^{(1)} \ket{{\bf f}^{(0)}} \; ,
\label{eq:dip_20}
\end{equation}
\end{widetext}
which are evaluated directly from Eqs.~\eqref{eq:RSPT_n2} and \eqref{eq:n2cub} as
\begin{equation}
c^{(2)}_{\bf 0}({\bf m}) = \frac{\braket{{\bf m}^{(0)}|\hat H^{(2)}|{\bf 0}^{(0)}} + \sum_{\bf l}\braket{{\bf m}^{(0)}|\hat H^{(1)}|{\bf l}^{(0)}}\,c^{(1)}_{\bf 0}({\bf l})}{E^{(0)}_{\bf 0}-E^{(0)}_{\bf m}} \; ,
\label{eq:c2}
\end{equation}
where ${\bf l}$ runs over the first-order list of $\ket{{\bf 0}}$. The quartic numerator [Eqs.~\eqref{eq:H2one}--\eqref{eq:H2three}] is nonzero only if ${\bf m}$ differs from ${\bf 0}$ in at most three modes, and each iterated cubic term only if ${\bf m}$ differs from ${\bf l}$ in at most three modes [Eqs.~\eqref{eq:H1one}--\eqref{eq:H1three}]; each piece of the numerator is tested for resonance as described in Sec.~\ref{sec:resonances}. The contribution $\bra{{\bf 0}^{(0)}} \hat{\boldsymbol{\mu}}^{(1)} \ket{{\bf f}^{(2)}}$ is obtained in the same way, with the roles of $\ket{{\bf 0}}$ and $\ket{{\bf f}}$ exchanged. Finally, the cross term is evaluated from the first-order list of $\ket{{\bf 0}}$ as
\begin{widetext}
\begin{equation}
\bra{{\bf 0}^{(1)}} \hat{\boldsymbol{\mu}}^{(1)} \ket{{\bf f}^{(1)}} = \sum_{\bf l} c^{(1)}_{\bf 0}({\bf l}) \sum_{k=1}^{M}\sum_{\sigma=\pm1} c^{(1)}_{\bf f}({\bf l}+\sigma{\bf 1}_k)\,\bra{{\bf l}^{(0)}} \hat{\boldsymbol{\mu}}^{(1)} \ket{({\bf l}+\sigma{\bf 1}_k)^{(0)}} \; ,
\label{eq:dip_11}
\end{equation}
\end{widetext}
where the coefficients $c^{(1)}_{\bf f}({\bf l}+\sigma{\bf 1}_k)$ are computed from Eq.~\eqref{eq:c1}, and tested for resonance, only for the configurations ${\bf l}+\sigma{\bf 1}_k$ that differ from ${\bf f}$ in at most three modes. In this way, neither $\ket{{\bf n}^{(2)}}$ nor any product space of configurations is stored: the work per transition is a loop over the $\mathcal{O}(M^3)$ configurations of a first-order list times the $M$ modes reached by $\hat{\boldsymbol{\mu}}^{(1)}$, and the memory is that of two first-order lists.

The dipole matrix elements entering Eqs.~\eqref{eq:dip_10}--\eqref{eq:dip_11} follow from the selection rule $\Delta n_l=\pm1$ of $\hat Q_l$ [Eq.~\eqref{eq:HO}]: between any two unperturbed configurations $\ket{{\bf m}^{(0)}}$ and $\ket{{\bf n}^{(0)}}$, the matrix element of $\hat{\boldsymbol{\mu}}^{(1)}$ is non-vanishing only when they differ by a single quantum in one mode $l$,
\begin{align}
\label{eq:mu_elem}
\bra{{\bf m}^{(0)}} \hat{\boldsymbol{\mu}}^{(1)} \ket{{\bf n}^{(0)}} = \sum_{l=1}^{M} \boldsymbol{\mu}_l &\left( \sqrt{\frac{n_l + 1}{2\omega_l}}\,\delta_{{\bf m},\,{\bf n}+{\bf 1}_l} \right.\nonumber \\
+ &\left.\sqrt{\frac{n_l}{2\omega_l}}\,\delta_{{\bf m},\,{\bf n}-{\bf 1}_l} \right) \; .
\end{align}
In each term of Eqs.~\eqref{eq:dip_10}--\eqref{eq:dip_11} the two configurations differ by $\sigma=\pm1$ quanta in mode $k$ only, so that a single term of Eq.~\eqref{eq:mu_elem} survives,
\begin{equation}
\bra{({\bf n}+\sigma{\bf 1}_k)^{(0)}} \hat{\boldsymbol{\mu}}^{(1)} \ket{{\bf n}^{(0)}} = \boldsymbol{\mu}_k\,\sqrt{\frac{n_k+\frac{1+\sigma}{2}}{2\omega_k}} \; ,
\label{eq:mu_elem_k}
\end{equation}
which is evaluated with ${\bf n}={\bf f}$ in Eq.~\eqref{eq:dip_10}, and analogously with ${\bf n}={\bf 0}$ for $\bra{{\bf 0}^{(0)}}\hat{\boldsymbol{\mu}}^{(1)}\ket{{\bf f}^{(1)}}$; with ${\bf n}={\bf f}$ in Eq.~\eqref{eq:dip_20}, and with ${\bf n}={\bf 0}$ for $\bra{{\bf 0}^{(0)}}\hat{\boldsymbol{\mu}}^{(1)}\ket{{\bf f}^{(2)}}$; and with ${\bf n}={\bf l}$ in Eq.~\eqref{eq:dip_11}, the matrix elements being real and symmetric. The zeroth-order amplitude $\bra{{\bf 0}^{(0)}}\hat{\boldsymbol{\mu}}^{(1)}\ket{{\bf f}^{(0)}}$ of Eq.~\eqref{eq:dip_full} is given by the same expression for ${\bf f}={\bf 1}_k$ and vanishes for all other final states.

\subsection{Diagrammatic Comparison with Green's-Function Approaches}
\label{sec:diagrams}

To clarify why local wavefunction-based perturbation theory resolves both intrinsic multiquantum frequency shifts and three-quantum spectral features that are absent in standard Brillouin-zone-sampled Green's-function approaches -- such as perturbative self-energy methods,\cite{lazzeri2003anharmonic,paulatto2013anharmonic,paulatto2015first} the self-consistent phonon (SCP) method,\cite{tadano2018first} and the time-dependent stochastic self-consistent harmonic approximation (TD-SSCHA)\cite{PhysRevB.96.014111,monacelli2021time,lihm2021gaussian} -- it is instructive to compare the two frameworks in the language of many-body perturbation theory.

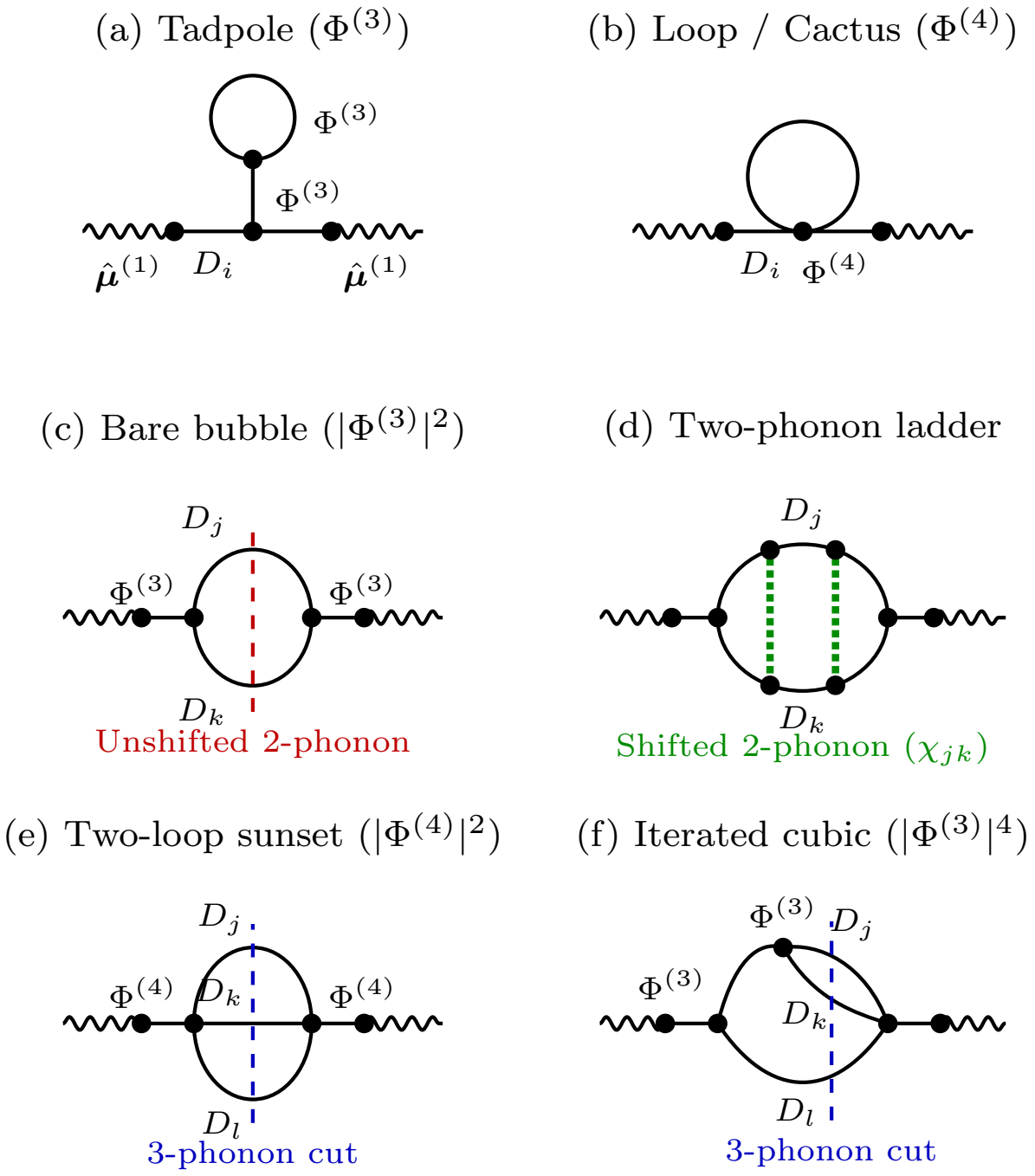
\begin{figure}[t]
\centering
\begin{tikzpicture}[
    >=stealth,
    photon/.style={decorate, decoration={snake, amplitude=1.4pt, segment length=4.5pt}, thick},
    phonon/.style={thick},
    vertex/.style={circle, fill=black, inner sep=1.5pt},
    rung/.style={densely dotted, green!55!black, ultra thick},
    cut/.style={dashed, thick},
    labelstyle/.style={font=\footnotesize},
    proplabel/.style={font=\scriptsize}
]

\begin{scope}[shift={(0,0)}]
    \node[labelstyle] at (0, 1.55) {(a) Tadpole ($\Phi^{(3)}$)};
    \draw[photon] (-1.3, 0) -- (-0.6, 0);
    \draw[phonon] (-0.6, 0) -- (0.6, 0);
    \draw[photon] (0.6, 0) -- (1.3, 0);
    \draw[phonon] (0, 0) -- (0, 0.55);
    \draw[phonon] (0, 0.87) circle (0.32);
    \node[vertex] at (-0.6, 0) {};
    \node[vertex] at (0.6, 0) {};
    \node[vertex] at (0, 0) {};
    \node[vertex] at (0, 0.55) {};
    \node[proplabel, below] at (-0.95, -0.06) {$\hat{\boldsymbol{\mu}}^{(1)}$};
    \node[proplabel, below] at (0.95, -0.06) {$\hat{\boldsymbol{\mu}}^{(1)}$};
    \node[proplabel, below] at (-0.3, -0.04) {$D_i$};
    \node[proplabel, right] at (0.05, 0.27) {$\Phi^{(3)}$};
    \node[proplabel, right] at (0.34, 0.87) {$\Phi^{(3)}$};
\end{scope}

\begin{scope}[shift={(4.2,0)}]
    \node[labelstyle] at (0, 1.55) {(b) Loop / Cactus ($\Phi^{(4)}$)};
    \draw[photon] (-1.3, 0) -- (-0.6, 0);
    \draw[phonon] (-0.6, 0) -- (0.6, 0);
    \draw[photon] (0.6, 0) -- (1.3, 0);
    \draw[phonon] (0, 0.42) circle (0.42);
    \node[vertex] at (-0.6, 0) {};
    \node[vertex] at (0.6, 0) {};
    \node[vertex] at (0, 0) {};
    \node[proplabel, below] at (-0.32, -0.04) {$D_i$};
    \node[proplabel, below] at (0.25, -0.04) {$\Phi^{(4)}$};
\end{scope}

\begin{scope}[shift={(0,-2.95)}]
    \node[labelstyle] at (0, 1.45) {(c) Bare bubble ($|\Phi^{(3)}|^2$)};
    \draw[photon] (-1.45, 0) -- (-0.85, 0);
    \draw[phonon] (-0.85, 0) -- (-0.45, 0);
    \draw[phonon] (-0.45, 0) arc (180:0:0.45 and 0.52);
    \draw[phonon] (-0.45, 0) arc (-180:0:0.45 and 0.52);
    \draw[phonon] (0.45, 0) -- (0.85, 0);
    \draw[photon] (0.85, 0) -- (1.45, 0);
    \draw[cut, red!75!black] (0, -0.72) -- (0, 0.72);
    \node[vertex] at (-0.85, 0) {};
    \node[vertex] at (0.85, 0) {};
    \node[vertex] at (-0.45, 0) {};
    \node[vertex] at (0.45, 0) {};
    \node[proplabel, above left] at (-0.08, 0.50) {$D_j$};
    \node[proplabel, below left] at (-0.08, -0.50) {$D_k$};
    \node[proplabel, left] at (-0.46, 0.22) {$\Phi^{(3)}$};
    \node[proplabel, right] at (0.46, 0.22) {$\Phi^{(3)}$};
    \node[proplabel, below, red!75!black] at (0, -0.74) {Unshifted 2-phonon};
\end{scope}

\begin{scope}[shift={(4.2,-2.95)}]
    \node[labelstyle] at (0, 1.45) {(d) Two-phonon ladder};
    \draw[photon] (-1.55, 0) -- (-1.0, 0);
    \draw[phonon] (-1.0, 0) -- (-0.65, 0);
    \draw[phonon] (-0.65, 0) arc (180:0:0.65 and 0.56);
    \draw[phonon] (-0.65, 0) arc (-180:0:0.65 and 0.56);
    \draw[phonon] (0.65, 0) -- (1.0, 0);
    \draw[photon] (1.0, 0) -- (1.55, 0);
    \draw[rung] (-0.25, -0.517) -- (-0.25, 0.517);
    \draw[rung] (0.25, -0.517) -- (0.25, 0.517);
    \node[vertex] at (-1.0, 0) {};
    \node[vertex] at (1.0, 0) {};
    \node[vertex] at (-0.65, 0) {};
    \node[vertex] at (0.65, 0) {};
    \node[vertex] at (-0.25, 0.517) {};
    \node[vertex] at (-0.25, -0.517) {};
    \node[vertex] at (0.25, 0.517) {};
    \node[vertex] at (0.25, -0.517) {};
    \node[proplabel, above] at (0, 0.56) {$D_j$};
    \node[proplabel, below] at (0, -0.56) {$D_k$};
    \node[proplabel, below, green!55!black] at (0, -0.76) {Shifted 2-phonon ($\chi_{jk}$)};
\end{scope}

\begin{scope}[shift={(0,-6.05)}]
    \node[labelstyle] at (0, 1.45) {(e) Two-loop sunset ($|\Phi^{(4)}|^2$)};
    \draw[photon] (-1.45, 0) -- (-0.85, 0);
    \draw[phonon] (-0.85, 0) -- (-0.45, 0);
    \draw[phonon] (-0.45, 0) arc (180:0:0.45 and 0.58);
    \draw[phonon] (-0.45, 0) -- (0.45, 0);
    \draw[phonon] (-0.45, 0) arc (-180:0:0.45 and 0.58);
    \draw[phonon] (0.45, 0) -- (0.85, 0);
    \draw[photon] (0.85, 0) -- (1.45, 0);
    \draw[cut, blue!75!black] (0, -0.76) -- (0, 0.76);
    \node[vertex] at (-0.85, 0) {};
    \node[vertex] at (0.85, 0) {};
    \node[vertex] at (-0.45, 0) {};
    \node[vertex] at (0.45, 0) {};
    \node[proplabel, above left] at (0.05, 0.56) {$D_j$};
    \node[proplabel, above left] at (0.05, 0.02) {$D_k$};
    \node[proplabel, below left] at (0.05, -0.56) {$D_l$};
    \node[proplabel, left] at (-0.46, 0.24) {$\Phi^{(4)}$};
    \node[proplabel, right] at (0.46, 0.24) {$\Phi^{(4)}$};
    \node[proplabel, below, blue!75!black] at (0, -0.78) {3-phonon cut};
\end{scope}

\begin{scope}[shift={(4.2,-6.05)}]
    \node[labelstyle] at (0, 1.45) {(f) Iterated cubic ($|\Phi^{(3)}|^4$)};
    \draw[photon] (-1.55, 0) -- (-1.05, 0);
    \draw[phonon] (-1.05, 0) -- (-0.65, 0);
    \draw[phonon] (-0.65, 0) .. controls (-0.5, 0.58) and (-0.28, 0.62) .. (-0.15, 0.58);
    \draw[phonon] (-0.15, 0.58) .. controls (0.12, 0.62) and (0.48, 0.46) .. (0.65, 0);
    \draw[phonon] (-0.15, 0.58) .. controls (0.08, 0.18) and (0.4, 0.08) .. (0.65, 0);
    \draw[phonon] (-0.65, 0) .. controls (-0.25, -0.60) and (0.25, -0.60) .. (0.65, 0);
    \draw[phonon] (0.65, 0) -- (1.05, 0);
    \draw[photon] (1.05, 0) -- (1.55, 0);
    \draw[cut, blue!75!black] (0.22, -0.74) -- (0.22, 0.78);
    \node[vertex] at (-1.05, 0) {};
    \node[vertex] at (1.05, 0) {};
    \node[vertex] at (-0.65, 0) {};
    \node[vertex] at (-0.15, 0.58) {};
    \node[vertex] at (0.65, 0) {};
    \node[proplabel, above] at (0.38, 0.52) {$D_j$};
    \node[proplabel, below] at (0.02, 0.28) {$D_k$};
    \node[proplabel, below] at (-0.05, -0.46) {$D_l$};
    \node[proplabel, left] at (-0.62, 0.30) {$\Phi^{(3)}$};
    \node[proplabel, above] at (-0.15, 0.62) {$\Phi^{(3)}$};
    \node[proplabel, below, blue!75!black] at (0.22, -0.76) {3-phonon cut};
\end{scope}
\end{tikzpicture}
\caption{Diagrammatic contributions to the infrared optical susceptibility $\alpha_{\mu\nu}(\omega)$ within the linear-dipole approximation ($\hat{\boldsymbol{\mu}}^{(1)}$, wavy lines). Solid lines denote phonon propagators ($D_i, D_j, D_k, D_l$), and $\Phi^{(3)}$ ($\Phi^{(4)}$) denote cubic (quartic) anharmonic vertices (or their non-perturbative SSCHA-averaged counterparts, $\stackrel{(3)}{\mathcal{D}}$ and $\stackrel{(4)}{\mathcal{D}}$). Practical implementations of perturbative self-energy methods, SCP, and TD-SSCHA include static renormalization of $\mathbf{D}$ via (a) tadpole and (b) cactus diagrams, together with dynamical two-phonon satellites from (c) the one-loop bubble diagram, where vertical dashed cuts (putting internal propagators on-shell in $\operatorname{Im}\alpha_{\mu\nu}$) yield two-phonon states at the unshifted sums $\Omega_j + \Omega_k$ of the renormalized fundamentals. The $\stackrel{(4)}{\mathcal{D}}$-dressed resummation of the bubble in TD-SSCHA adds contact four-phonon interactions between the two propagators, but not the cubic-exchange rungs [$\propto(\Phi^{(3)})^2$] of (d). Wavefunction-based DVPT2 naturally incorporates (d) the internal two-phonon vertex ladder (vertical dotted rungs), including both contact quartic and cubic-exchange interactions, responsible for the complete intrinsic overtone and combination anharmonicity constants $\chi_{jk}$, as well as three-phonon cuts ($D_j, D_k, D_l$) from (e) the two-loop sunset diagram ($|\Phi^{(4)}|^2$) and (f) two-loop iterated cubic and mixed cubic--quartic diagrams ($|\Phi^{(3)}|^4$ and $\Phi^{(4)}|\Phi^{(3)}|^2$), which endow three-quantum transitions with IR intensity.}
\label{fig:feynman}
\end{figure}

When electro-optical anharmonicity is neglected -- i.e., retaining only the linear dipole operator $\hat{\boldsymbol{\mu}}^{(1)}$ in Eq.~\eqref{eq:mu_lin} -- the infrared absorption cross section at $T = 0\text{ K}$ is governed by the imaginary part of the dressed one-phonon Green's function matrix $\mathbf{D}(\omega)$ contracted with the mode dipole derivatives $\boldsymbol{\mu}_i$, where $\mathbf{D}(\omega)$ satisfies the Dyson equation
\begin{equation}
\mathbf{D}(\omega) = \mathbf{D}^{(0)}(\omega) + \mathbf{D}^{(0)}(\omega)\,\boldsymbol{\Pi}(\omega)\,\mathbf{D}(\omega) \; ,
\end{equation}
where $\mathbf{D}^{(0)}(\omega)$ is the bare (or variationally renormalized) diagonal harmonic propagator and $\boldsymbol{\Pi}(\omega)$ is the irreducible phonon self-energy matrix. In practical solid-state Green's-function implementations,\cite{lazzeri2003anharmonic,paulatto2013anharmonic,paulatto2015first,tadano2018first,PhysRevB.96.014111,monacelli2021time,lihm2021gaussian} static renormalization of the single-phonon frequencies is governed by tadpole [Fig.~\ref{fig:feynman}(a)] and one-loop/cactus [Fig.~\ref{fig:feynman}(b)] diagrams, while the dynamical self-energy $\boldsymbol{\Pi}(\omega)$ is evaluated at the one-loop ``bubble'' level [Fig.~\ref{fig:feynman}(c)] or, within full TD-SSCHA linear response, by dressing the two-phonon propagator with the SSCHA-averaged four-phonon tensor $\overset{(4)}{\mathcal{D}}$ in an RPA-like geometric series sandwiched between cubic vertices $\overset{(3)}{\mathcal{D}}$.\cite{monacelli2021time,lihm2021gaussian} While this resummation captures mode-mixing and contact four-phonon screening, truncating the self-energy at the two-phonon propagator level still imposes two fundamental limitations on the resulting multiquantum spectrum:
\begin{enumerate}
\item \emph{Absence of complete intrinsic overtone and combination shifts:} Inside a bare one-loop bubble [Fig.~\ref{fig:feynman}(c)], the two internal propagators \(D_{j}\) and \(D_{k}\) propagate independently without mutual scattering, placing $T$ = 0 K two-phonon absorption poles strictly at the unshifted sums of the renormalized fundamentals (\(\Omega_j + \Omega_k\), or \(2\Omega_i\) for overtones). Even when contact \(\overset{(4)}{\mathcal{D}}\) interactions are resummed as in TD-SSCHA, the self-energy omits the internal cubic-exchange ladder rungs [\(\propto (\Phi^{(3)})^2\), Fig.~\ref{fig:feynman}(d)] required to recover the complete state-specific anharmonicity constants \(\chi _{jk}\) of bound two-phonon states.\cite{cohen1969two,ruvalds1970two,zawadowski1970indirect,kimball1981anharmonicity} 

\item \emph{Absence of three-quantum excitations:} Because the dynamical self-energy in both one-loop schemes and TD-SSCHA is closed at the two-phonon propagator level, unitarity cuts expose exclusively two-phonon intermediate states, completely missing three-quantum transitions unless computationally prohibitive two-loop self-energy diagrams are included.
\end{enumerate}

In contrast, working directly in the multimode harmonic Fock space $\{\ket{{\bf n}^{(0)}}\}$ at $\Gamma$, DVPT2 naturally overcomes both limitations:
\begin{enumerate}

\item \emph{Intrinsic overtone and combination shifts:} Second-order energy corrections yield explicit state-dependent anharmonicity constants $\chi_{jk}$ built from $\Phi^{(3)}$ and $\Phi^{(4)}$, so that overtone and combination transition frequencies [Eq.~\eqref{eq:ir_int}] satisfy $\omega_{{\bf 2}_i} = 2\tilde{\omega}_i + 2\chi_{ii} \neq 2\tilde{\omega}_i$ and $\omega_{{\bf 1}_i + {\bf 1}_j} = \tilde{\omega}_i + \tilde{\omega}_j + \chi_{ij} \neq \tilde{\omega}_i + \tilde{\omega}_j$, where $\tilde{\omega}_i \equiv \omega_{{\bf 1}_i} = E_{{\bf 1}_i} - E_{{\bf 0}}$ denotes the anharmonic fundamental frequency (the wavefunction counterpart of the renormalized quasiparticle pole $\Omega_i$). In diagrammatic terms, this incorporates the two-phonon vertex interactions [Fig.~\ref{fig:feynman}(d)] required to shift bound two-phonon states away from the non-interacting sum of single-phonon fundamentals.

\item \emph{Three-quantum intensities:} Expanding the perturbed vibrational eigenstates to first order in $\hat{H}^{(2)}$ and second order in $\hat{H}^{(1)}$ (excluding near-degenerate denominators) mixes bright one-quantum fundamentals $\ket{{\bf 1}_i^{(0)}}$ with three-quantum states $\ket{{\bf f}^{(0)}} \in \{\ket{{\bf 3}_i^{(0)}}, \ket{{\bf 2}_i^{(0)} + {\bf 1}_j^{(0)}}, \ket{{\bf 1}_i^{(0)} + {\bf 1}_j^{(0)} + {\bf 1}_k^{(0)}}\}$ even when only the linear dipole operator $\hat{\boldsymbol{\mu}}^{(1)}$ is retained. For instance, the excited-state mixing term $\bra{{\bf 0}^{(0)}} \hat{\boldsymbol{\mu}}^{(1)} \ket{{\bf f}^{(2)}}$ in Eq.~\eqref{eq:3quanta_dip} takes the explicit form
\begin{align}
\bra{{\bf 0}^{(0)}} \hat{\boldsymbol{\mu}}^{(1)} \ket{{\bf f}^{(2)}} &=
\sum_{i=1}^{M} \bra{{\bf 0}^{(0)}} \hat{\boldsymbol{\mu}}^{(1)} \ket{{\bf 1}_i^{(0)}} \nonumber \\
&\times \left[
\frac{H^{(2)}_{{\bf 1}_i,{\bf f}}}{\Delta E_{{\bf f},{\bf 1}_i}} + \sum_{{\bf m}}{}^{'} \frac{H^{(1)}_{{\bf 1}_i,{\bf m}} H^{(1)}_{{\bf m},{\bf f}}}{\Delta E_{{\bf f},{\bf m}}\,\Delta E_{{\bf f},{\bf 1}_i}}
\right] \; ,
\label{eq:dvpt2_3quanta}
\end{align}
where $H^{(p)}_{{\bf a},{\bf b}} = \bra{{\bf a}^{(0)}}\hat{H}^{(p)}\ket{{\bf b}^{(0)}}$ ($p=1,2$) are the cubic ($\Phi^{(3)}$) and quartic ($\Phi^{(4)}$) coupling matrix elements, $\ket{{\bf m}^{(0)}}$ runs over 
intermediate configurations carrying zero, two or four quanta, and $\Delta E_{{\bf a},{\bf b}} = E^{(0)}_{{\bf a}} - E^{(0)}_{{\bf b}}$ denotes non-resonant harmonic energy denominators (with the $\bra{{\bf 0}^{(2)}}\hat{\boldsymbol{\mu}}^{(1)}\ket{{\bf f}^{(0)}}$ and $\bra{{\bf 0}^{(1)}}\hat{\boldsymbol{\mu}}^{(1)}\ket{{\bf f}^{(1)}}$ channels entering analogously). Squaring the total transition dipole maps onto the exact three-phonon self-energy cuts captured by DVPT2: the $|\Phi^{(4)}|^2$ term corresponds to the \emph{two-loop sunset diagram} [Fig.~\ref{fig:feynman}(e)], while the $|\Phi^{(3)}|^4$ and mixed $\Phi^{(4)}|\Phi^{(3)}|^2$ terms correspond to \emph{two-loop iterated cubic and cubic--quartic diagrams} [Fig.~\ref{fig:feynman}(f)].
\end{enumerate}
Whenever phonon dispersion is weak enough for multiquantum excitations to remain localized, restricting these anharmonic couplings to $\Gamma$ thus provides a highly efficient framework that captures bound multiquantum shifts and three-quantum intensities omitted, or only partially recovered, by standard one-loop or ring-resummed Green's-function spectra.

\section{Computational Details}

All periodic density functional theory (DFT) and anharmonic vibrational calculations were performed with a developmental version of the \textsc{Crystal23} program.~\cite{Erba2023} Electronic exchange and correlation were described with the global hybrid PBE0 functional,~\cite{Adamo1999jcp} augmented by Grimme's D3 dispersion correction with Becke--Johnson damping [PBE0-D3(BJ)].~\cite{GRIMMED3,grimme2011effect} The overlap truncation thresholds for Coulomb and exchange direct lattice series were set to $10^{-10}$, $10^{-10}$, $10^{-10}$, $10^{-10}$, and $10^{-20}$ (see \texttt{TOLINTEG} keyword in the User's Manual), and the self-consistent field (SCF) energy was converged to $10^{-10}$~Ha. Harmonic \(\Gamma \)-point frequencies and normal-mode eigenvectors were obtained by diagonalizing the mass-weighted Hessian constructed from central finite differences (\(0.003\text{ \AA}\) steps) of analytical forces,\cite{pascale2004vibrational} while Born effective charge tensors were evaluated analytically via the coupled-perturbed Kohn--Sham (CPKS) scheme.\cite{maschio3} The anharmonic 3M4T PES was constructed along the mass-weighted $\Gamma$-point normal coordinates by finite differences of analytical gradients, with displacement steps of 0.9 classical harmonic turning-point amplitudes. All three-mode force constants were obtained from the gradients of the one- and two-mode displaced configurations, without additional displaced geometries.~\cite{PARTI_ANHARM} VSCF calculations were performed as described in Ref.~\citenum{PARTII_ANHARM}, for all configurations with up to two quanta.
In DVPT2, the resonance criteria of Eqs.~\eqref{eq:res_dE}--\eqref{eq:res_c} were applied with $\Delta E_{\mathrm{res}} = 200$~cm$^{-1}$ in all calculations; the values of $\kappa_{\mathrm{res}}$ are given below for each system.

\textit{Brucite.} Kohn--Sham orbitals were expanded in all-electron pob-TZVP-rev2 Gaussian-type basis sets.~\cite{vilela2019bsse} Reciprocal-space integration was performed on an $8\times8\times8$ Monkhorst--Pack mesh (65 symmetry-unique $\mathbf{k}$-points). Full geometry optimization of the $P\bar{3}m1$ primitive cell ($Z = 1$) yielded $a = 3.125$~\AA{} and $c = 4.542$~\AA. The harmonic IR-active $A_{2u}$ and Raman-active $A_{1g}$ O--H stretching modes are found at 3824.1 and 3767.0~cm$^{-1}$, respectively. All 12 optical modes of the primitive cell were coupled in the anharmonic treatment: the $E_g$, $E_u$, $A_{1g}$, and $A_{2u}$ lattice and O--H librational modes between 301 and 889~cm$^{-1}$, and the two O--H stretches. In DVPT2 and VQDPT2, $\kappa_{\mathrm{res}}$ was set to 0.2 (with $\Delta E_{\mathrm{res}} = 200~\mathrm{cm}^{-1}$), enabling variational treatment of the strong Darling--Dennison couplings among the two- and three-quantum O--H stretching states.

\textit{Crystalline N$_2$O.} Diffraction measurements on solid N$_2$O report an average cubic $Pa\bar{3}$ structure, owing to static head-to-tail orientational disorder of the molecules along the $\langle 111 \rangle$ body diagonals.~\cite{hamilton1961,mills1991} Modeling this system within a periodic primitive cell ($Z = 4$) requires an orientationally ordered configuration. This lifts inversion symmetry and reduces the symmetry to the non-centrosymmetric subgroup $P2_13$ (No.~198, point group $T$). Because the molecular dipole moment of N$_2$O is very small ($\approx 0.16$~D) and intermolecular interactions are dominated by quadrupolar and dispersion forces, the ordered cell closely reproduces the vibrational splittings and IR intensities of the intramolecular modes of the experimental solid. The same functional and integral thresholds as for brucite were used, with all-electron pob-TZVP-rev2 basis sets,~\cite{vilela2019bsse} and a $6\times6\times6$ Monkhorst--Pack mesh (24 symmetry-unique $\mathbf{k}$-points). Full geometry optimization, with forces converged to $10^{-5}$~Ha~bohr$^{-1}$, yielded a lattice constant $a = 5.574$~\AA. The 20 low-frequency external modes (3 acoustic translations and 17 optical librations and translations below 150~cm$^{-1}$) were frozen in the anharmonic treatment. The 16 intramolecular normal modes were coupled explicitly: the $\omega_2$ bends, the $\omega_1$ symmetric stretches, and the $\omega_3$ antisymmetric stretches. In DVPT2 calculations, \(\kappa _{\mathrm{res}}\) was set to 0.4 so that only genuinely near-singular couplings are discarded, whereas moderate interactions are retained in the perturbative sums. In VQDPT2, where flagged couplings are restored variationally within the polyad subspaces rather than omitted, a tighter threshold of \(\kappa_{\mathrm{res}} = 0.1\) was adopted for both polyad construction and external perturbative dressing, allowing all moderately strong Fermi and Darling--Dennison interactions to be diagonalized explicitly. The simulated spectra in Fig.~\ref{fig:n2o_IR} were broadened with Lorentzian functions of 6~cm$^{-1}$ full width at half maximum (FWHM), using 0~K integrated intensities per unit cell.

\section{Results and Discussion}

\subsection{Brucite, Mg(OH)$_2$}

\begin{figure}[t!!]
    \centering \includegraphics[width=0.9\linewidth]{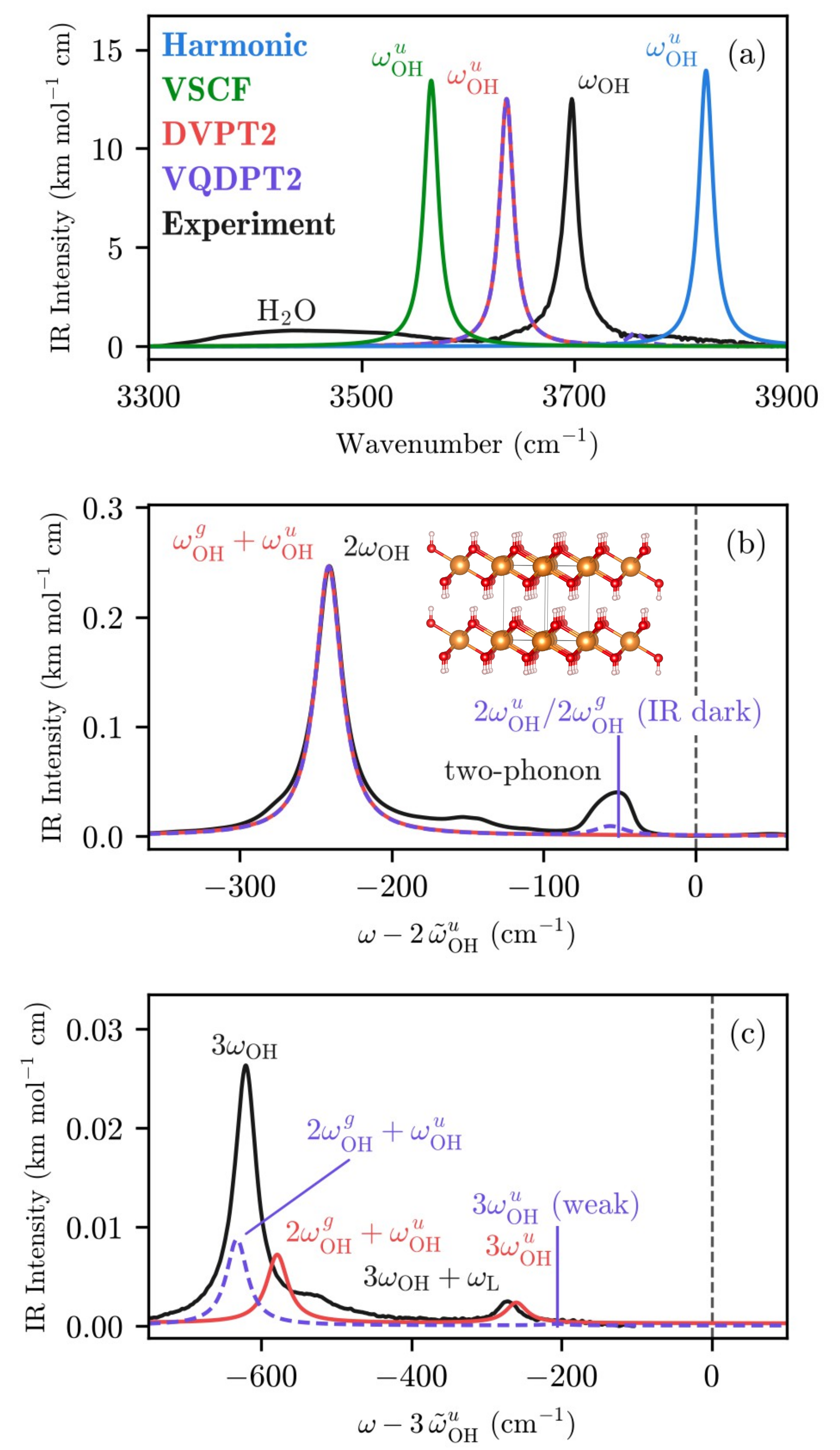}
    \caption{IR spectrum of brucite in the region of the O--H stretching fundamental (a), first overtone (b), and second overtone (c). Calculated spectra are harmonic (blue), VSCF (green), DVPT2 (red), and VQDPT2 (purple dashed), obtained at the PBE0-D3 level. Each calculated band is broadened with a Lorentzian whose half-width matches that of the main experimental band: 8~cm$^{-1}$ in (a), 10.5~cm$^{-1}$ in (b), and 17~cm$^{-1}$ in (c). Experimental spectra (black) are from Ref.~\citenum{balan2022molecular}: the MIR absorbance in (a) and the NIR Kubelka--Munk function in (b) and (c), each after subtraction of a lower-envelope baseline. The MIR spectrum is scaled so that the maximum of the $\omega_{\mathrm{OH}}$ band matches that of the DVPT2/VQDPT2 spectrum, and the NIR spectrum so that the maximum of the $2\omega_{\mathrm{OH}}$ band matches that of the DVPT2/VQDPT2 spectrum. Panels (b) and (c) therefore share one intensity scale, independent of that of panel (a). In (b) and (c) the abscissa is the shift from $n$ times the anharmonic $A_{2u}$ O--H stretching fundamental $\tilde{\omega}_{\mathrm{OH}}^u$ of each method (3636.6~cm$^{-1}$ for DVPT2/VQDPT2 and 3698~cm$^{-1}$ for experiment), with $n$ the number of quanta; the dashed vertical line marks zero shift. Vertical purple markers indicate the VQDPT2 positions of the IR-dark $2\omega_{\mathrm{OH}}^u/2\omega_{\mathrm{OH}}^g$ ($A_{1g}$) states in (b) and the weak upper $3\omega_{\mathrm{OH}}^u$ ($A_{2u}$) partner in (c). The inset in (b) shows the layered crystal structure of brucite, and the broad feature near 3430~cm$^{-1}$ in (a) arises from adsorbed water.}
  \label{fig:brucita_IR}
\end{figure}

Brucite [$\mathrm{Mg(OH)_2}$] crystallizes in the trigonal space group $P\bar{3}m1$ ($Z = 1$, $5$ atoms and $15$ normal modes per primitive cell), consisting of edge-sharing $\mathrm{MgO_6}$ octahedral layers interleaved with hydroxyl (O--H) groups oriented parallel to the crystallographic $c$ axis, see inset of Fig.~\ref{fig:brucita_IR}(b). Within the primitive cell, the two symmetry-equivalent, antiparallel O--H oscillators couple weakly to form an in-phase Raman-active symmetric stretching mode ($A_{1g}$, $\omega_{\mathrm{OH}}^g$) and an out-of-phase IR-active antisymmetric stretching mode ($A_{2u}$, $\omega_{\mathrm{OH}}^u$). Because the interlayer hydroxyl groups are well separated and experience negligible hydrogen bonding, brucite serves as a canonical inorganic benchmark for strongly localized O--H stretching anharmonicity.

Previous first-principles studies of anharmonicity in brucite primarily solved one- or two-dimensional numerical Schr\"odinger equations along decoupled O--H stretching coordinates to obtain the fundamental and first overtone frequencies,\cite{pascale2004vibrational, tosoni2005quantum, hermansson2009anharmonic} or combined 1D Morse-like potentials with full-BZ one-loop self-energy calculations to interpret near-IR overtones alongside dispersive lattice combination bands.\cite{balan2022molecular} Here, we focus specifically on the IR-active O--H stretching fundamental ($A_{2u}$, $\omega_{\mathrm{OH}}^u$) and its first and second overtones ($2\omega_{\mathrm{OH}}$ and $3\omega_{\mathrm{OH}}$), which exemplify the physical regime where a fully coupled multimode $\Gamma$-point treatment is rigorously justified. Owing to the weak interlayer interaction, the O--H stretching branches exhibit minimal phonon dispersion across the Brillouin zone, whereas the large on-site anharmonicity ($\chi_{\mathrm{OH,OH}} \approx -90~\mathrm{cm}^{-1}$)\cite{hermansson2009anharmonic, balan2022molecular} shifts the two-quantum excitation well below the narrow two-phonon continuum, stabilizing $2\omega_{\mathrm{OH}}$ as a sharp, localized bound biphonon. By contrast, the satellite combination bands flanking $\omega_{\mathrm{OH}}$ in experimental mid-IR spectra couple the hydroxyl stretch to strongly dispersive low-frequency lattice phonons; these excitations remain unbound two-phonon continua governed by the full-BZ two-phonon density of states,\cite{balan2022molecular} for which a local treatment captures only the $\mathbf{q}=\mathbf{0}$ edge. Unlike earlier reduced-dimensionality schemes, local DVPT2 and VQDPT2 treat the O--H stretches together with the O--H librational/bending and lattice modes on an equal footing and directly provide the mechanical IR intensities of $2\omega_{\mathrm{OH}}$ and $3\omega_{\mathrm{OH}}$ alongside their anharmonic frequency shifts.

Figure~\ref{fig:brucita_IR} compares the calculated and experimental IR spectra of brucite in the regions of the O--H stretching fundamental and of its first and second overtones. At the fundamental [panel~(a)], DVPT2 and VQDPT2 yield identical results, placing the IR-active $A_{2u}$ band ($\omega_{\mathrm{OH}}^u$) at $3636.6~\mathrm{cm}^{-1}$, $61~\mathrm{cm}^{-1}$ below the experimental maximum of the powder spectrum ($3698~\mathrm{cm}^{-1}$).\cite{balan2022molecular} The harmonic and VSCF values err in opposite directions, by $+126$ and $-132~\mathrm{cm}^{-1}$, respectively. Since this residual error at the fundamental largely reflects the underlying DFT harmonic description of the O--H stretch, we analyze the overtones in terms of their anharmonic shifts, $\omega - n\,\tilde{\omega}_{\mathrm{OH}}^u$, measured relative to $n$ times the anharmonic fundamental $\tilde{\omega}_{\mathrm{OH}}^u$ of each method [panels~(b) and (c)].

In the first-overtone region [panel~(b)], the IR-active two-quantum state transforming as $A_{2u}$ is the normal-mode combination $\omega_{\mathrm{OH}}^g + \omega_{\mathrm{OH}}^u$ (which corresponds in a local-mode basis to the antisymmetric combination of two quanta localized on a single O--H bond). Because this state is isolated within the $A_{2u}$ symmetry block, DVPT2 and VQDPT2 coincide on its position and intensity: both lie $241~\mathrm{cm}^{-1}$ below $2\tilde{\omega}_{\mathrm{OH}}^u$, matching the experimental $2\omega_{\mathrm{OH}}$ biphonon shift quantitatively. The weaker experimental band at $-51~\mathrm{cm}^{-1}$ ($7345~\mathrm{cm}^{-1}$) has been attributed to a two-phonon continuum of O--H stretching modes carrying one quantum on each of two neighboring hydroxyl groups.\cite{balan2022molecular} Within the $A_{1g}$ symmetry block, variational Darling--Dennison coupling between $2\omega_{\mathrm{OH}}^g$ and $2\omega_{\mathrm{OH}}^u$ in VQDPT2 splits the two eigenstates into the $A_{1g}$ partner of the bound local-mode biphonon at $-272~\mathrm{cm}^{-1}$ and an upper $A_{1g}$ state (corresponding to one quantum on each O--H group) pushed up to $-51~\mathrm{cm}^{-1}$ [purple vertical marker in panel~(b)]. Because both states transform as $A_{1g}$, they are strictly IR-dark at $\Gamma$, gaining weak IR intensity in experiment only through phonon dispersion away from the zone center.

The second-overtone region [panel~(c)] provides a stringent test of multiquantum mode coupling, as two $A_{2u}$ three-quantum configurations, $2\omega_{\mathrm{OH}}^g + \omega_{\mathrm{OH}}^u$ and $3\omega_{\mathrm{OH}}^u$, interact strongly via Darling--Dennison resonance. When this coupling is omitted in DVPT2 (red curve), the lower $2\omega_{\mathrm{OH}}^g + \omega_{\mathrm{OH}}^u$ state appears at $-579~\mathrm{cm}^{-1}$ -- underestimating the experimental $3\omega_{\mathrm{OH}}$ shift ($-621~\mathrm{cm}^{-1}$) by $42~\mathrm{cm}^{-1}$ -- while the upper $3\omega_{\mathrm{OH}}^u$ state lies at $-260~\mathrm{cm}^{-1}$ with comparable intensity. Restoring the $2\omega_{\mathrm{OH}}^g + \omega_{\mathrm{OH}}^u \leftrightarrow 3\omega_{\mathrm{OH}}^u$ interaction variationally in VQDPT2 (purple dashed curve) repels the two states strongly:
\begin{enumerate}
\item The lower eigenstate (predominantly $2\omega_{\mathrm{OH}}^g + \omega_{\mathrm{OH}}^u$, corresponding to the $A_{2u}$ local-mode $3\omega_{\mathrm{OH}}$ overtone) shifts down to $-632~\mathrm{cm}^{-1}$, within $11~\mathrm{cm}^{-1}$ of the experimental $-621~\mathrm{cm}^{-1}$ band, and yields a shift ratio $\Delta\omega_3 / \Delta\omega_2 = 2.62$ in quantitative agreement with the experimental value of $2.58$ (both below the isolated-Morse value of $3$ due to residual inter-hydroxyl coupling).
\item Simultaneously, constructive state mixing transfers oscillator strength from $3\omega_{\mathrm{OH}}^u$ into the lower $2\omega_{\mathrm{OH}}^g + \omega_{\mathrm{OH}}^u$ eigenstate, increasing its intensity by about 25\% relative to DVPT2. The remaining intensity deficit relative to the normalized experimental spectrum reflects the neglect of electrical (electro-optical) anharmonicity, which is known to contribute comparably to mechanical anharmonicity for high-order X--H stretching overtones.\cite{hermansson2009anharmonic}
\item The upper Darling--Dennison partner ($3\omega_{\mathrm{OH}}^u$, corresponding in a local basis to two quanta on one O--H bond and one on its neighbor) is pushed upward to $-205~\mathrm{cm}^{-1}$ and becomes nearly IR-dark [purple vertical marker in panel~(c)] due to destructive interference among its mechanical transition-dipole contributions. While including electro-optical anharmonicity ($\hat{\boldsymbol{\mu}}^{(2)}$ and $\hat{\boldsymbol{\mu}}^{(3)}$) could lift this cancellation and give the $-205~\mathrm{cm}^{-1}$ state finite intensity, the main experimental feature at $-272~\mathrm{cm}^{-1}$ ($10822~\mathrm{cm}^{-1}$) lies $\sim 65~\mathrm{cm}^{-1}$ lower and remains consistent with a combination of $3\omega_{\mathrm{OH}}$ with a lattice phonon ($3\omega_{\mathrm{OH}} + \omega_{\mathrm{L}}$).\cite{martens1976,balan2022molecular}
\end{enumerate}

\begin{figure*}[t!!]
    \centering
    \includegraphics[width=0.9\linewidth]{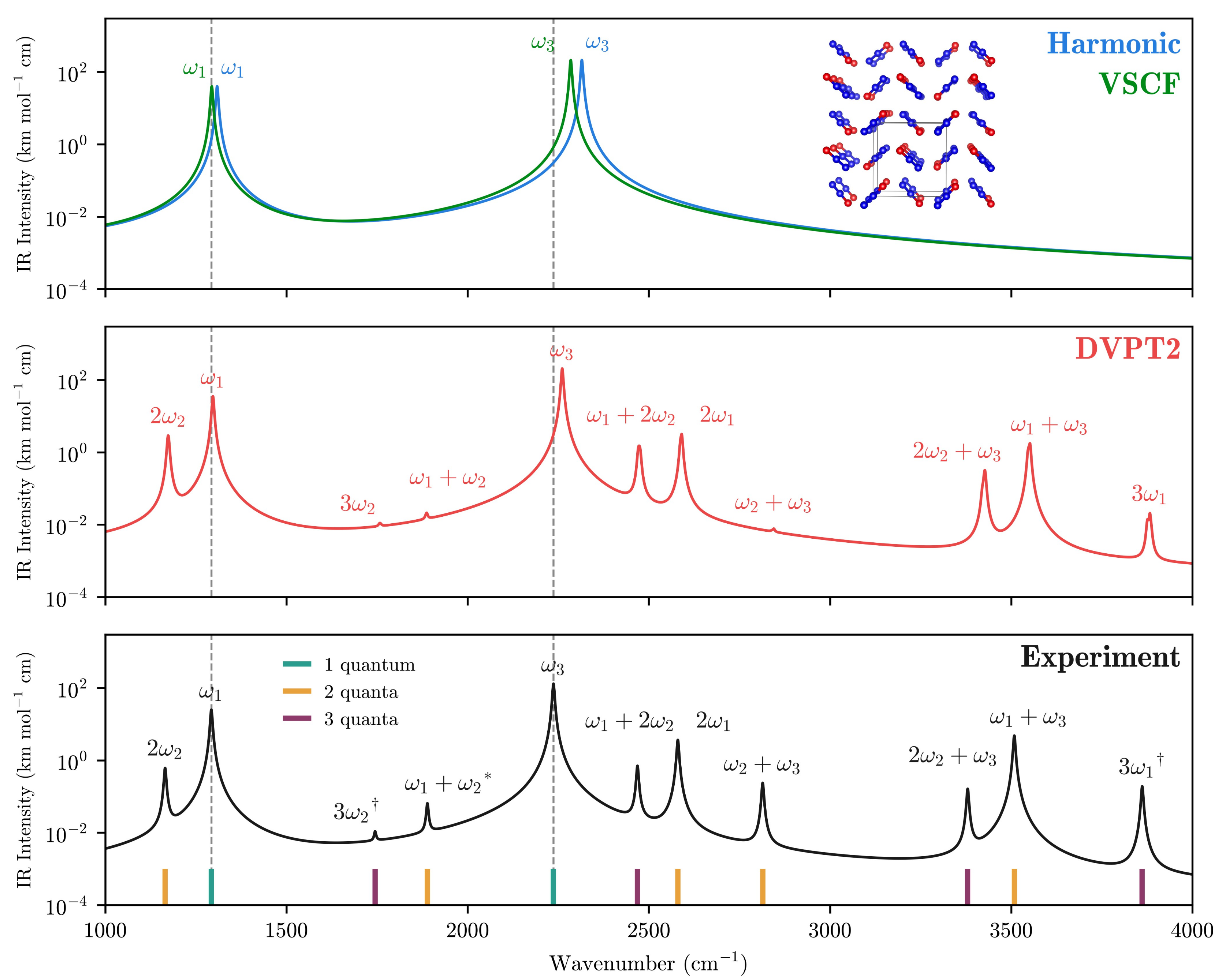}
    \caption{Infrared spectrum of crystalline N$_2$O in the 1000--4000~cm$^{-1}$ region, on a logarithmic intensity scale. Top: harmonic (blue) and VSCF (green) spectra. Middle: DVPT2 spectrum. Near-singular couplings with $|\Delta E| < 200$~cm$^{-1}$ and $|h/\Delta E| \geq 0.4$ are treated as resonances and removed. Bottom: experimental spectrum of crystalline N$_2$O from Hudson \textit{et al.} at low temperature (10 K).\cite{hudson2017infrared} ${}^{*}$The $\omega_1+\omega_2$ intensity is estimated from the gas-phase ratio of its band strength to that of $\omega_3$,\cite{toth1993line} multiplied by the crystalline $\omega_3$ band strength. ${}^{\dagger}$The $3\omega_2$ and $3\omega_1$ intensities are estimated in the same way.\cite{toth1993line,toth1999line} Their positions take the gas-phase band origin and add 1.5 times the crystal-minus-gas shift measured for $2\omega_2$ and $2\omega_1$, respectively. All spectra are plotted as sums of Lorentzians with 6~cm$^{-1}$ FWHM, using intensities in km~mol$^{-1}$ per unit cell ($Z=4$). Grey dashed lines mark the experimental $\omega_1$ (1292.9~cm$^{-1}$) and $\omega_3$ (2237.0~cm$^{-1}$) positions. In the bottom panel, vertical sticks mark the number of quanta of each feature: one (teal), two (yellow) or three (light blue).}
    \label{fig:n2o_IR}
\end{figure*}

\subsection{Crystalline Nitrous Oxide, N$_2$O}

Crystalline nitrous oxide ($\mathrm{N_2O}$, space group \(P2_{1}3\), four molecules per primitive cell, see inset in top panel of Fig. \ref{fig:n2o_IR}) provides an ideal benchmark system for our local anharmonic perturbative framework. Earlier theoretical treatments of its multiphonon spectrum relied either on empirical exciton and induced-dipole models for two-phonon states\cite{schettino1975cooperative} or on isolated-molecule DFT anharmonic calculations in rare-gas matrices,\cite{lapinski2001vibrations} whereas a fully periodic first-principles simulation encompassing two- and three-quantum IR intensities has remained lacking. Because the intramolecular stretching ($\omega_1$, $\omega_3$) and bending ($\omega_2$) vibrations of $\mathrm{N_2O}$ are governed by strong covalent bonds and interact only weakly across the molecular lattice, their phonon dispersion is narrow and their overtone and combination excitations detach cleanly from the multiphonon continua as sharp, localized bound states.\cite{gellini1997three} Experimentally, solid $\mathrm{N_2O}$ exhibits a remarkably rich mid-IR spectrum spanning fundamentals, binary overtones and combinations ($2\omega_1$, $2\omega_2$, $2\omega_3$, $\omega_1+\omega_2$, $\omega_1+\omega_3$, $\omega_2+\omega_3$), and bound three-phonon complexes ($2\omega_2+\omega_3$, $\omega_1+2\omega_2$),\cite{gellini1997three, hudson2017infrared} shaped by strong cubic and quartic intramolecular couplings. Within the double-harmonic approximation, all multiquantum features vanish identically and the bright $\omega_1$ and $\omega_3$ fundamentals are systematically blue-shifted. By contrast, local DVPT2 natively captures both the intrinsic anharmonic shifts $\chi_{jk}$ of the bound two- and three-phonon states and the mechanical intensity-borrowing pathways from the bright fundamentals, reproducing the full experimental band progression.

Figure~\ref{fig:n2o_IR} compares the simulated infrared absorption spectra of crystalline \(\mathrm{N}_{\mathrm{2}}\mathrm{O}\) in the \(1000\text{--}4000\text{ cm}^{-1}\) spectral window at the harmonic, VSCF, and DVPT2 levels of theory against the experimental reference low-temperature crystal spectrum~\cite{hudson2017infrared} and gas-phase line lists.~\cite{toth1993line,toth1999line}  Within the harmonic approximation (top panel, blue curve), only the two IR-active (\(F\)) stretching fundamentals appear: the symmetric N--O/N--N stretch \(\omega_{1}\) at \(1308.9\text{ cm}^{-1}\) (\(376.4\text{ km mol}^{-1}\) per unit cell) and the antisymmetric stretch \(\omega_{3}\) at \(2315.3\text{ cm}^{-1}\) (\(1987.8\text{ km mol}^{-1}\)), both significantly blue-shifted relative to the experimental low-temperature (10 K) crystal positions of \(1292.9\text{ cm}^{-1}\) and \(2237.0\text{ cm}^{-1}\) (indicated by the vertical dashed lines).~\cite{hudson2017infrared} The bending fundamental \(\omega_{2}\) lies below the displayed spectral range, with computed harmonic IR-active components at \(598.7\) and \(599.0\text{ cm}^{-1}\) (experiment: \(589.0\text{ cm}^{-1}\)).~\cite{hudson2017infrared}  Including diagonal anharmonicity via VSCF (top panel, green curve) substantially improves the fundamental frequencies, red-shifting \(\omega_{1}\) to \(1294.0\text{ cm}^{-1}\) and \(\omega_{3}\) to \(2284.7\text{ cm}^{-1}\) (and \(\omega_{2}\) to \(590.9\text{--}591.1\text{ cm}^{-1}\)), while leaving the fundamental intensities nearly unchanged (\(375.4\text{ km mol}^{-1}\) for \(\omega_{1}\) and \(1982.1\text{ km mol}^{-1}\) for \(\omega_{3}\)). However, because VSCF retains a single-configuration Hartree-product wavefunction and evaluates transition dipoles from mean-field states, all overtone and combination transitions remain strictly absent from the spectrum. When off-diagonal mode couplings are incorporated through deperturbed VPT2 (middle panel, red curve), the simulated spectrum reproduces the entire multiquantum progression observed experimentally (bottom panel, black curve) across three orders of magnitude in absorbance. The \(\omega_{1}\) and \(\omega_{3}\) fundamentals shift to \(1297.3\text{ cm}^{-1}\) (\(331.3\text{ km mol}^{-1}\)) and \(2261.2\text{ cm}^{-1}\) (\(1940.3\text{ km mol}^{-1}\)), respectively (with \(\omega_{2}\) at \(588.3\text{--}588.6\text{ cm}^{-1}\), within \(0.7\text{ cm}^{-1}\) of experiment). Beyond the fundamentals, DVPT2 simultaneously captures all five two-quantum bands and all four three-quantum bands present in the \(1000\text{--}4000\text{ cm}^{-1}\) range:
\begin{itemize}
\item \emph{Two-quantum overtones and combinations:} The stretching overtone \(2\omega_1\) (\(2587.4\text{--}2591.0\text{ cm}^{-1}\), \(36.1\text{ km mol}^{-1}\); experiment: \(2580.2\text{ cm}^{-1}\)), the bending overtone \(2\omega_2\) (\(1172.3\text{--}1176.1\text{ cm}^{-1}\), \(33.8\text{ km mol}^{-1}\); experiment: \(1165.3\text{ cm}^{-1}\)), and the stretching combination \(\omega_1 + \omega_3\) (\(3546.1\text{--}3552.1\text{ cm}^{-1}\), \(23.2\text{ km mol}^{-1}\); experiment: \(3508.7\text{ cm}^{-1}\)) closely match the experimental positions and relative band strengths. The much weaker bend--stretch combinations \(\omega_1 + \omega_2\) (\(1884.0\text{--}1887.9\text{ cm}^{-1}\), \(0.08\text{ km mol}^{-1}\); experiment: \(1889.1\text{ cm}^{-1}\)) and \(\omega_2 + \omega_3\) (\(2839.4\text{--}2845.8\text{ cm}^{-1}\), \(0.02\text{ km mol}^{-1}\); experiment: \(2814.3\text{ cm}^{-1}\)) are likewise resolved with the correct intensity ordering.
\item \emph{Three-quantum overtones and combinations:} Even without a variational diagonalization step, the non-resonant perturbative wavefunction corrections recover all four three-quantum features in the experimental spectrum: \(\omega_1 + 2\omega_2\) (\(2470.0\text{--}2477.5\text{ cm}^{-1}\), \(15.6\text{ km mol}^{-1}\); experiment: \(2468.8\text{ cm}^{-1}\)), \(2\omega_2 + \omega_3\) (\(3419.4\text{--}3429.5\text{ cm}^{-1}\), \(2.7\text{ km mol}^{-1}\); experiment: \(3380.1\text{ cm}^{-1}\)), the \(3\omega_1\) stretching overtone (resolved as a narrow factor-group doublet at \(3875.7\) and \(3882.9\text{ cm}^{-1}\), \(0.23\text{ km mol}^{-1}\); gas-phase reference: \(3836.4\text{ cm}^{-1}\)),~\cite{toth1999line} and the weak \(3\omega_2\) bending overtone (\(1755.2\text{--}1762.4\text{ cm}^{-1}\), \(0.03\text{ km mol}^{-1}\); gas-phase reference: \(1749.1\text{ cm}^{-1}\)).~\cite{toth1993line}
\end{itemize}
Importantly, because DVPT2 evaluates state-specific second-order energies and second-order wavefunctions directly in the \(\Gamma \)-point normal-mode basis rather than truncating at a single-bubble self-energy or ring-resummed susceptibility, it naturally captures both the intrinsic multiquantum anharmonic shifts (\(\chi _{jk}\)) of two- and three-quantum states and three-quantum dipole intensities while avoiding divergent denominators through resonance deperturbation. 

\begin{figure}[t!!]
    \centering \includegraphics[width=1.00\linewidth]{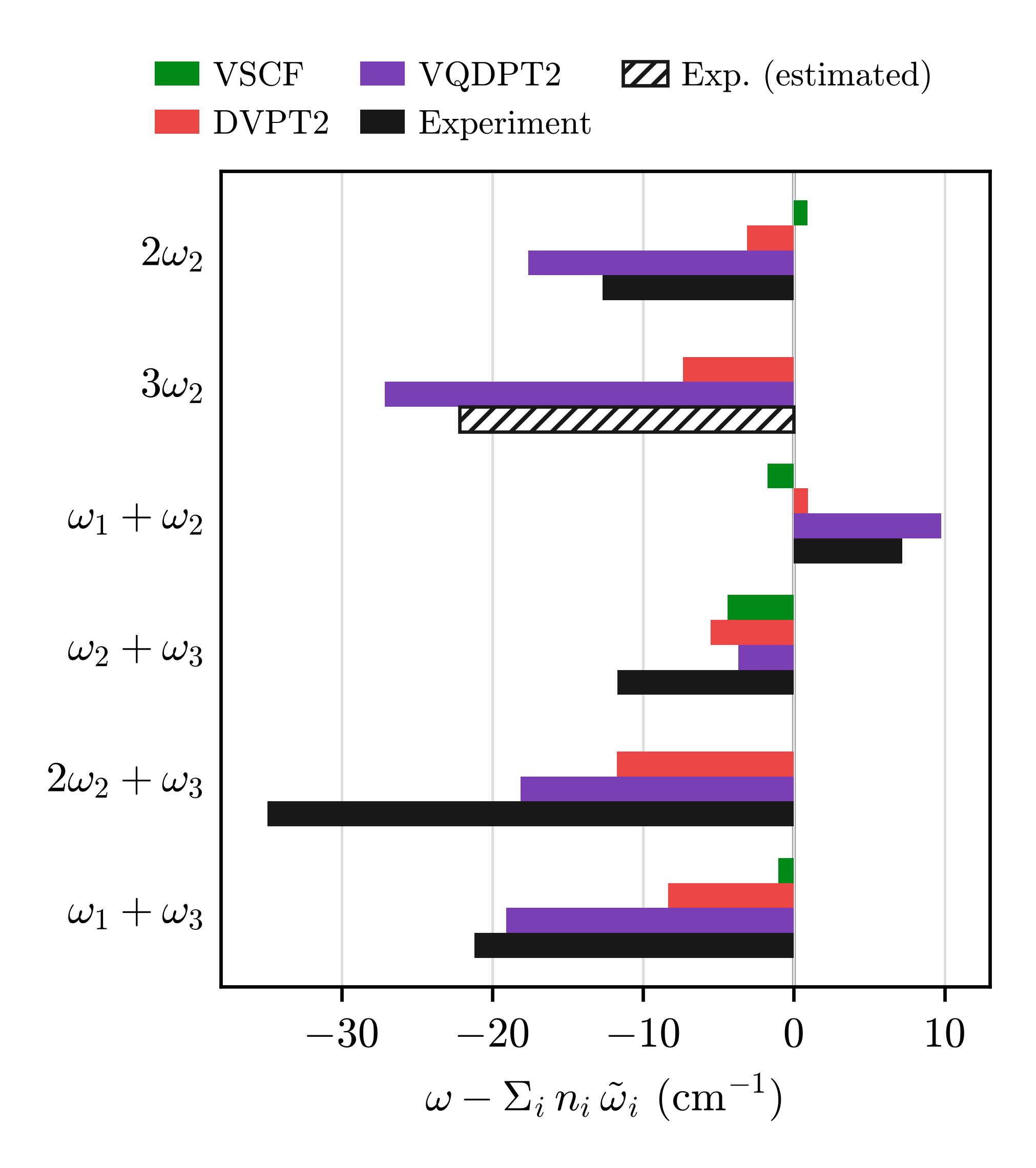}
    \caption{Anharmonic shifts of the overtones and combination bands of crystalline \(\mathrm{N}_{\mathrm{2}}\mathrm{O}\), \(\omega - \sum_i n_i\tilde{\omega}_i\), where \(n_{i}\) are the quanta of each mode in the band and \(\tilde{\omega }_{i}\) are the anharmonic fundamentals of each method. VSCF (green), DVPT2 (red), and VQDPT2 (purple) results are obtained at the PBE0-D3(BJ) level. DVPT2 removes resonances with \(\vert{}\Delta E\vert{} < 200\text{ cm}^{-1}\) and \(\vert{}h/\Delta E\vert{} \geq 0.4\), whereas VQDPT2 treats couplings with \(\vert{}\Delta E\vert{} < 200\text{ cm}^{-1}\) and \(\vert{}h/\Delta E\vert{} \geq 0.1\) variationally. VQDPT2 band positions are computed as the mean energies of the eigenstates with dominant $(n_1,n_2,n_3)$ character, weighted by their zeroth-order IR intensities. Experimental values (black) are from Ref.~\citenum{hudson2017infrared}. The hatched bar for $3\omega_2$ is estimated from the gas-phase band origin~\cite{toth1993line} plus 1.5 times the crystal-minus-gas shift of $2\omega_2$. VSCF values are shown only for two-quantum bands. The strongly mixed $\omega_1+2\omega_2$/$2\omega_1$ Fermi doublet is omitted (see text).}
\label{fig:n2o_shift}
\end{figure}

To isolate genuine multiquantum anharmonicity from residual errors on the underlying fundamentals, Fig.~\ref{fig:n2o_shift} analyzes the net anharmonic band shifts, $\omega - \sum_i n_i\tilde{\omega}_i$, evaluated relative to the sum of the corresponding anharmonic fundamentals $\tilde{\omega}_i$ of each method (omitting the strongly mixed $\omega_1 + 2\omega_2 / 2\omega_1$ Fermi doublet, whose splitting requires higher-order and four-mode couplings absent from the present 3M4T PES).\footnote{While VQDPT2 reproduces the experimental centroid of the observed $\omega_1 + 2\omega_2 / 2\omega_1$ doublet (part of the $2\omega_1 / \omega_1 + 2\omega_2 / 4\omega_2$ Fermi triad) within $2\text{ cm}^{-1}$, it overestimates its splitting ($145$ vs.\ $111\text{ cm}^{-1}$). Notably, no uniform rescaling of the 3M4T force constants simultaneously reproduces both the $\omega_1 + 2\omega_2 / 2\omega_1$ splitting and that of the lower $\omega_1 / 2\omega_2$ dyad, indicating that the vibrational-state dependence of the Fermi interaction is governed by higher-order (quintic and beyond) and four-mode couplings absent from the present 3M4T PES.} Because VSCF neglects off-diagonal mode couplings, its predicted shifts remain close to zero across all two-quantum bands, whereas DVPT2 recovers the correct sign of every shift while underestimating their magnitude whenever strong Fermi interactions are screened out by the deperturbation thresholds. Restoring these resonant couplings variationally within VQDPT2 ($|\Delta E| < 200\text{ cm}^{-1}$ and $|h/\Delta E| \geq 0.1$) substantially improves the entire $\omega_1 \approx 2\omega_2$ Fermi-coupled manifold: it brings the $\omega_1 + \omega_3$ shift within $2\text{ cm}^{-1}$ of experiment, recovers the positive anharmonic shift of $\omega_1 + \omega_2$ ($+9\text{ cm}^{-1}$ vs.\ $+7\text{ cm}^{-1}$ experimentally) induced by upward repulsion from its Fermi partner $3\omega_2$, and markedly improves the negative shifts of the bending overtones $2\omega_2$ and $3\omega_2$ compared with DVPT2. 

\section{Conclusions and Perspectives}

We have developed a periodic second-order vibrational perturbation theory (VPT2) framework for simulating multiquantum infrared spectra of crystalline solids within the local ($\Gamma$-point) approximation. By treating cubic and quartic anharmonic couplings directly in the multimode harmonic Fock space up to three-quantum excitations, the formulation captures both the intrinsic anharmonic shifts of bound overtones and combination bands and the mechanical intensity-borrowing pathways that activate harmonically forbidden two- and three-quantum transitions. Near-degenerate Fermi and Darling--Dennison interactions are resolved either through state-specific deperturbation (DVPT2) or via variational diagonalization within decoupled quasi-degenerate polyad subspaces (VQDPT2). Natively implemented in the \textsc{Crystal} electronic structure package by evaluating one-mode harmonic-oscillator integrals on the fly on a three-mode quartic potential energy surface (3M4T), the method avoids storing high-dimensional configuration spaces and remains computationally inexpensive once the anharmonic force field is determined.

A diagrammatic comparison in the language of many-body perturbation theory clarifies how this local wavefunction framework complements Brillouin-zone-sampled Green's-function methods. Whereas practical one-loop and ring-resummed Green's-function schemes capture full phonon dispersion and unbound two-phonon continua, they omit the cubic-exchange ladder rungs needed for complete intrinsic two-phonon shifts and close the self-energy below the three-phonon level. Conversely, whenever vibrational dispersion is sufficiently weak that multiquantum excitations detach from the multiphonon continuum as localized bound states, $\Gamma$-point DVPT2 and VQDPT2 recover both the state-specific two-phonon anharmonic shifts and the two-loop sunset and iterated-cubic intensity-borrowing pathways to three-quantum states.

Benchmarks on two prototypical solids confirm the accuracy of the approach. In brucite [$\mathrm{Mg(OH)_2}$], local DVPT2 and VQDPT2 reproduce the experimental anharmonic shift of the bound $2\omega_{\mathrm{OH}}$ biphonon quantitatively ($-241~\mathrm{cm}^{-1}$), while variational Darling--Dennison mixing in VQDPT2 brings both the $3\omega_{\mathrm{OH}}$ shift ($-632$ vs.\ $-621~\mathrm{cm}^{-1}$ experimentally) and the $\Delta\omega_3/\Delta\omega_2$ shift ratio ($2.62$ vs.\ $2.58$) into quantitative agreement with experiment and enhances the mechanical $3\omega_{\mathrm{OH}}$ intensity. In crystalline \(\mathrm{N}_{\mathrm{2}}\mathrm{O}\), a 16-mode DVPT2 calculation resolves all five two-quantum and all four three-quantum bands across three orders of magnitude in absorbance, while VQDPT2 restores the strong \(\omega_1 \simeq 2\omega_2\) Fermi-resonance repulsions to bring the multiquantum band shifts into close agreement with experiment.

Several natural extensions will broaden the scope of this perturbative framework in future work. Combining the VQDPT2 polyad eigenvectors directly with the full second-order deperturbed transition dipole amplitudes will enable quantitative intensity predictions across strongly mixed Fermi and Darling--Dennison multiplets. The extension of the response formalism from transition dipoles to polarizability derivatives will provide direct access to anharmonic, overtone, and combination Raman spectra of solids. Incorporating nonlinear dipole and polarizability derivatives (electro-optical anharmonicity) beyond the linear-dipole approximation will eliminate the intensity deficit observed for high-order O--H stretching overtones such as \(3\omega_{\mathrm{OH}}\) in brucite.

\appendix
\section{One-Mode Harmonic-Oscillator Integrals}
\label{app:ho}

In atomic units ($\hbar = 1$), the nonzero matrix elements of powers of the mass-weighted normal coordinate $\hat Q$ between eigenstates $\ket{n}$ of a one-dimensional harmonic oscillator of frequency $\omega$ (listed for upward transitions $n \le n'$, with downward transitions obtained by Hermitian conjugation) are
\begin{align}
\bra{n}\hat Q\ket{n+1} &= \sqrt{\frac{n+1}{2\omega}}, \nonumber\\
\bra{n}\hat Q^2\ket{n} &= \frac{n+\tfrac12}{\omega}, \nonumber\\
\bra{n}\hat Q^2\ket{n+2} &= \frac{\sqrt{(n+1)(n+2)}}{2\omega}, \nonumber\\
\bra{n}\hat Q^3\ket{n+1} &= 3\left(\frac{n+1}{2\omega}\right)^{3/2}, \label{eq:HO}\\
\bra{n}\hat Q^3\ket{n+3} &= \frac{\sqrt{(n+1)(n+2)(n+3)}}{(2\omega)^{3/2}}, \nonumber\\
\bra{n}\hat Q^4\ket{n} &= \frac{3}{2\omega^2}\left[\left(n+\tfrac12\right)^2+\tfrac14\right], \nonumber\\
\bra{n}\hat Q^4\ket{n+2} &= \frac{\left(n+\tfrac32\right)\sqrt{(n+1)(n+2)}}{\omega^2}, \nonumber\\
\bra{n}\hat Q^4\ket{n+4} &= \frac{\sqrt{(n+1)(n+2)(n+3)(n+4)}}{4\omega^2}. \nonumber
\end{align}
All other matrix elements vanish identically.

\section{Dunham Anharmonicity Constants}
\label{app:chi}

Evaluating the sums over shifts in Eq.~\eqref{eq:Ecub} using the harmonic-oscillator matrix elements of Appendix~\ref{app:ho} and combining $E^{\mathrm{cub}}_{{\bf n}}$ with $E^{\mathrm{quart}}_{{\bf n}}$ casts the VPT2 energy into the Dunham expansion in powers of $(n_i + \tfrac{1}{2})$.\cite{wilson1955molecular,barone2005anharmonic} In atomic units ($\hbar = 1$), the diagonal and off-diagonal anharmonicity constants $\chi_{ii}$ and $\chi_{ij}$ ($i \neq j$) are given by
\begin{align}
\chi_{ii} &= \frac{1}{16\,\omega_i^2} \left[
\Phi_{iiii} 
- \frac{5\,\Phi_{iii}^2}{3\,\omega_i^2} 
- \sum_{j \neq i} \frac{\Phi_{iij}^2 \left(8\omega_i^2 - 3\omega_j^2\right)}{\omega_j^2 \left(4\omega_i^2 - \omega_j^2\right)}
\right] \; , \label{eq:chi_ii} \\
\chi_{ij} &= \frac{1}{4\,\omega_i\omega_j} \left[
\Phi_{iijj} 
- \frac{\Phi_{iii}\Phi_{ijj}}{\omega_i^2} 
- \frac{\Phi_{jjj}\Phi_{iij}}{\omega_j^2}\right. \nonumber \\
&\left.- \frac{2\,\Phi_{iij}^2}{4\omega_i^2 - \omega_j^2} 
- \frac{2\,\Phi_{ijj}^2}{4\omega_j^2 - \omega_i^2} \right. \nonumber \\
& \left. + \sum_{k \neq i,j} \left(
-\frac{\Phi_{iik}\Phi_{jjk}}{\omega_k^2} 
+ \frac{2\,\Phi_{ijk}^2 \left(\omega_i^2 + \omega_j^2 - \omega_k^2\right)}{\Delta_{ijk}}
\right)
\right] \; , \label{eq:chi_ij}
\end{align}
where
\begin{equation}
\Delta_{ijk} = \left[(\omega_i + \omega_j)^2 - \omega_k^2\right]\left[(\omega_i - \omega_j)^2 - \omega_k^2\right]
\end{equation}
is the three-mode Fermi denominator, and the constant zero-point offset $G_0$ (independent of the quantum numbers) is
\begin{align}
G_0 &= \frac{1}{64}\sum_i \frac{\Phi_{iiii}}{\omega_i^2} 
- \frac{7}{576}\sum_i \frac{\Phi_{iii}^2}{\omega_i^4} \nonumber \\
&+ \frac{3}{64}\sum_{i \neq j} \frac{\Phi_{iij}^2}{\omega_i^2\left(4\omega_i^2 - \omega_j^2\right)} 
- \frac{1}{4}\sum_{i<j<k} \frac{\Phi_{ijk}^2}{\Delta_{ijk}} \; . \label{eq:G0}
\end{align}
Within the DVPT2 scheme of Sec.~\ref{sec:resonances}, any individual resonant term in Eqs.~\eqref{eq:chi_ii}--\eqref{eq:G0} whose denominator $(2\omega_i - \omega_j)$, $(2\omega_j - \omega_i)$, or $(\omega_i \pm \omega_j \pm \omega_k)$ satisfies the Fermi-resonance criteria is excluded from the sum.

\section{Closed-Form Transition Dipole Matrix Elements and State Norms}
\label{app:intensities}

This appendix collects closed-form expressions obtained from Eqs.~\eqref{eq:dip_10}--\eqref{eq:dip_11} in the absence of resonant terms.

For two-quantum transitions, inserting Eq.~\eqref{eq:n1} into Eq.~\eqref{eq:2quanta_dip} and summing over the intermediate single-quantum states $\ket{{\bf 1}_l^{(0)}}$ yields compact closed-form expressions in terms of the cubic force constants and normal-mode dipole derivatives (in atomic units, $\hbar = 1$):
\begin{align}
\bra{{\bf 0}} \hat{\boldsymbol{\mu}}^{(1)} \ket{{\bf 2}_i} &= \sum_{l=1}^{M}{}^{'} \frac{\boldsymbol{\mu}_l \, \Phi_{iil}}{2\sqrt{2}\,\omega_i \left(4\omega_i^2 - \omega_l^2\right)} \; , \label{eq:mu_overtone} \\
\bra{{\bf 0}} \hat{\boldsymbol{\mu}}^{(1)} \ket{{\bf 1}_i + {\bf 1}_j} &= \sum_{l=1}^{M}{}^{'} \frac{\boldsymbol{\mu}_l \, \Phi_{ijl}}{2\sqrt{\omega_i\omega_j} \left[(\omega_i + \omega_j)^2 - \omega_l^2\right]}  \; , \label{eq:mu_comb}
\end{align}
where Eq.~\eqref{eq:mu_comb} holds for $i < j$, and the primed sums exclude any term satisfying the Fermi-resonance conditions ($2\omega_i \approx \omega_l$ or $\omega_i + \omega_j \approx \omega_l$). The sums include $l=i$ (and $l=j$); for $l = i$ in Eq.~\eqref{eq:mu_overtone}, the diagonal intrinsic cubic contribution simplifies to $\bra{{\bf 0}} \hat{\boldsymbol{\mu}}^{(1)} \ket{{\bf 2}_i}_{\textup{diag}} = \boldsymbol{\mu}_i \Phi_{iii} / (6\sqrt{2}\,\omega_i^{3})$.

For fundamental transitions ($\ket{{\bf f}^{(0)}} = \ket{{\bf 1}_i^{(0)}}$), collecting the normalization and state-mixing terms in Eq.~\eqref{eq:1quanta_dip} yields the explicit closed-form transition dipole
\begin{equation}
\label{eq:mu_fund}
\bra{{\bf 0}} \hat{\boldsymbol{\mu}}^{(1)} \ket{{\bf 1}_i} = \frac{1}{\sqrt{2\omega_i}}\left[\boldsymbol{\mu}_i\left(1 + \mathcal{T}_i\right) + \sum_{l \neq i}{}^{'} \boldsymbol{\mu}_l\,\mathcal{C}_{il}\right] \; .
\end{equation}
Here \(\mathcal{T}_{i}\) collects the \(\mathcal{O}(\lambda^2)\) normalization factor \(-\frac{1}{2}\left(\mathinner{\langle \mathbf{0}^{(1)}|{}\mathbf{0}^{(1)}\rangle }+\mathinner{\langle \mathbf{1}_{i}^{(1)}|{}\mathbf{1}_{i}^{(1)}\rangle }\right)\) together with all diagonal state-mixing terms. In this combination, every contribution involving exclusively spectator modes ($j, k \neq i$) cancels identically between the two norms and the mixing terms, so that every surviving term carries at least one index $i$. Defining \(\sigma_{jk} = \omega_j + \omega_k\), the diagonal factor reads
\begin{widetext}
\begin{align}
\mathcal{T}_{i} &= \frac{11\,\Phi_{iii}^2}{144\,\omega_i^5} - \frac{\Phi_{iiii}}{16\,\omega_i^3}
+ \sum_{j \neq i}{}^{'} \left[ \frac{\Phi_{iii}\Phi_{ijj}}{16\,\omega_i^4\omega_j}
- \frac{\Phi_{iijj}}{16\,\omega_i^2\omega_j}
- \frac{\Phi_{iij}^2 \left(4\omega_i^3 - 4\omega_i^2\omega_j - 10\,\omega_i\omega_j^2 - 3\,\omega_j^3\right)}{16\,\omega_i^3\omega_j^3\left(2\omega_i + \omega_j\right)^2}
- \frac{\Phi_{ijj}^2 \left(3\omega_i^2 - 4\omega_j^2\right)}{8\,\omega_i^2\omega_j\left(\omega_i^2 - 4\omega_j^2\right)^2} \right] \nonumber \\
&\quad + \sum_{j \neq i}\sum_{k \neq i} \frac{\Phi_{iij}\Phi_{jkk}}{16\,\omega_i^2\omega_j^2\omega_k}
- \sum_{\substack{j<k \\ j,k \neq i}}{}^{'} \frac{\Phi_{ijk}^2\,\sigma_{jk}\left(3\omega_i^2 - \sigma_{jk}^2\right)}{8\,\omega_i^2\omega_j\omega_k\left(\omega_i^2 - \sigma_{jk}^2\right)^2} \; . \label{eq:C_ii}
\end{align}
\end{widetext}
The off-diagonal mixing coefficients ($l \neq i$) are written with $D_{il} = \omega_i^2 - \omega_l^2$, with the indices $k$ and $m$ running over modes different from $i$ and $l$ unless stated otherwise:
\begin{widetext}
\begin{align}
\mathcal{C}_{il} = \frac{1}{4D_{il}} \Bigg\{ & \sum_{k=1}^{M}\frac{\Phi_{ilkk}}{\omega_k}
- \frac{5\,\Phi_{iii}\Phi_{iil}}{3\,\omega_i^3}
- \frac{\Phi_{iil}\Phi_{ill}\left(4\omega_i + \omega_l\right)\left(\omega_i + \omega_l\right)}{\omega_i^2\omega_l^2\left(2\omega_i + \omega_l\right)}
- \frac{\Phi_{ill}\Phi_{lll}\left(\omega_i^2 - 6\omega_l^2\right)}{\omega_l^3\left(\omega_i^2 - 4\omega_l^2\right)} \nonumber \\
& - \sum_{k}\left[ \frac{\Phi_{iil}\Phi_{ikk}}{\omega_i^2\omega_k}
+ \frac{\Phi_{ill}\Phi_{lkk}}{\omega_l^2\omega_k}
+ \frac{\Phi_{ikl}}{\omega_k^2}\sum_{m}\frac{\Phi_{kmm}}{\omega_m} \right] \nonumber \\
& - \sum_{k}{}^{'}\left[ \frac{\Phi_{iik}\Phi_{ikl}\left(4\omega_i + 3\omega_k\right)}{\omega_i\omega_k^2\left(2\omega_i + \omega_k\right)}
+ \frac{\Phi_{llk}\Phi_{ikl}\left(\omega_i^2 - \omega_l^2 - 4\omega_l\omega_k - 3\omega_k^2\right)}{\omega_l\omega_k^2\left[\omega_i^2 - (\omega_l + \omega_k)^2\right]}
- \frac{2\,\Phi_{ikk}\Phi_{lkk}}{\omega_k\left(\omega_i^2 - 4\omega_k^2\right)} \right] \nonumber \\
& + \sum_{k<m}{}^{'} \frac{2\,\Phi_{ikm}\Phi_{lkm}\,\sigma_{km}}{\omega_k\omega_m\left(\omega_i^2 - \sigma_{km}^2\right)} \Bigg\} \; . \label{eq:C_il}
\end{align}
\end{widetext}
The first term, in which the sum over $k$ includes $k=i$ and $k=l$, is the effective bilinear coupling between $\hat Q_i$ and $\hat Q_l$ generated by the quartic constants averaged over the zero-point motion of each mode $k$. In each term of Eqs.~\eqref{eq:C_ii}--\eqref{eq:C_il}, every mode other than $i$ (and $l$) appears an even number of times, as required by the $\Delta n=\pm1$ selection rule of $\hat{\boldsymbol{\mu}}^{(1)}$. The primed sums exclude near-degenerate Fermi denominators ($\omega_i \approx 2\omega_j$, $\omega_i \approx \omega_j + \omega_k$), and $\mathcal{C}_{il}$ is omitted for $\omega_i \approx \omega_l$ (1:1 near-degeneracies, including symmetry-degenerate partners).

Because all configurations $\ket{({\bf n}+\bm\delta)^{(0)}}$ in Eq.~\eqref{eq:n1} are mutually orthogonal, the squared norm $\braket{{\bf n}^{(1)}|{\bf n}^{(1)}}$ entering the normalization of Eq.~\eqref{eq:1quanta_dip}, as evaluated in the implementation for arbitrary states, is obtained directly by squaring each expansion coefficient in Eq.~\eqref{eq:n1}:
\begin{widetext}
\begin{align}
\braket{{\bf n}^{(1)}|{\bf n}^{(1)}}
 &= \sum_i \sum_{\alpha\in\{\pm1,\pm3\}} \frac{1}{\alpha^2\,\omega_i^2}
 \left| \frac{\Phi_{iii}}{6}\bra{n_i}\hat Q_i^3\ket{n_i+\alpha} + S_i\bra{n_i}\hat Q_i\ket{n_i+\alpha}\right|^2 \nonumber\\
 &\quad + \sum_{i<j}\Bigg[ \left(\frac{\Phi_{iij}}{2}\right)^2 \sum_{\alpha\in\{\pm2\}}\sum_{\beta\in\{\pm1\}}
 \frac{\left|\bra{n_i}\hat Q_i^2\ket{n_i+\alpha}\right|^2 \left|\bra{n_j}\hat Q_j\ket{n_j+\beta}\right|^2}{(\alpha\omega_i+\beta\omega_j)^2} \nonumber\\
 &\qquad\qquad + \left(\frac{\Phi_{ijj}}{2}\right)^2 \sum_{\alpha\in\{\pm1\}}\sum_{\beta\in\{\pm2\}}
 \frac{\left|\bra{n_i}\hat Q_i\ket{n_i+\alpha}\right|^2 \left|\bra{n_j}\hat Q_j^2\ket{n_j+\beta}\right|^2}{(\alpha\omega_i+\beta\omega_j)^2}\Bigg] \label{eq:norm_n1}\\
 &\quad + \sum_{i<j<k}\Phi_{ijk}^2 \sum_{\alpha,\beta,\gamma\in\{\pm1\}}
 \frac{\left|\bra{n_i}\hat Q_i\ket{n_i+\alpha}\right|^2\left|\bra{n_j}\hat Q_j\ket{n_j+\beta}\right|^2\left|\bra{n_k}\hat Q_k\ket{n_k+\gamma}\right|^2}{(\alpha\omega_i+\beta\omega_j+\gamma\omega_k)^2} \; . \nonumber
\end{align}
\end{widetext}
In particular, evaluating Eq.~\eqref{eq:norm_n1} for the ground state $\ket{{\bf 0}^{(0)}}$ (where only positive shifts $\alpha,\beta,\gamma > 0$ survive, and $S_i = \sum_{j\neq i}\Phi_{ijj}/(4\omega_j)$) yields
\begin{widetext}
\begin{equation}
\label{eq:norm_0}
\braket{{\bf 0}^{(1)}|{\bf 0}^{(1)}} = \sum_i \left[\frac{1}{32\,\omega_i^3}\left(\sum_{j=1}^{M}\frac{\Phi_{ijj}}{\omega_j}\right)^2 + \frac{\Phi_{iii}^2}{432\,\omega_i^5}\right] + \sum_{i \neq j} \frac{\Phi_{iij}^2}{16\,\omega_i^2\omega_j(2\omega_i + \omega_j)^2} + \sum_{i<j<k} \frac{\Phi_{ijk}^2}{8\,\omega_i\omega_j\omega_k(\omega_i + \omega_j + \omega_k)^2} \; ,
\end{equation}
\end{widetext}
where the inner sum over $j$ includes $j=i$, the first term arising from the $\alpha=1$ one-mode state (intrinsic $\Phi_{iii}$ plus spectator force) and the second from $\alpha=3$. The corresponding norm of the excited states is not needed in closed form, since it is already absorbed in $\mathcal{T}_i$ of Eq.~\eqref{eq:C_ii}.

Finally, for three-quantum transitions ($\ket{{\bf f}^{(0)}} \in \{\ket{{\bf 3}_i^{(0)}}, \ket{{\bf 2}_i^{(0)} + {\bf 1}_j^{(0)}}, \ket{{\bf 1}_i^{(0)} + {\bf 1}_j^{(0)} + {\bf 1}_k^{(0)}}\}$), Eq.~\eqref{eq:3quanta_dip} separates naturally into a direct quartic contribution $\bra{{\bf 0}}\hat{\boldsymbol{\mu}}^{(1)}\ket{{\bf f}}_{\textup{quart}}$ (from $\ket{{\bf 0}^{(2),\mathrm{quart}}}$ and $\ket{{\bf f}^{(2),\mathrm{quart}}}$) and an iterated cubic contribution $\bra{{\bf 0}}\hat{\boldsymbol{\mu}}^{(1)}\ket{{\bf f}}_{\textup{cub}}$ (from $\ket{{\bf 0}^{(2),\mathrm{cub}}}$, $\ket{{\bf f}^{(2),\mathrm{cub}}}$, and the cross term $\bra{{\bf 0}^{(1)}}\hat{\boldsymbol{\mu}}^{(1)}\ket{{\bf f}^{(1)}}$). Evaluating the quartic channel from Eq.~\eqref{eq:n2quart} yields the explicit closed-form expressions (within the 3M4T representation, where four-mode constants $\Phi_{ijkl}$ vanish):
\begin{widetext}
\begin{align}
\bra{{\bf 0}} \hat{\boldsymbol{\mu}}^{(1)} \ket{{\bf 3}_i}_{\textup{quart}} &= \frac{\sqrt{3}\,\boldsymbol{\mu}_i\,\Phi_{iiii}}{96\,\omega_i^{7/2}} 
+ \sum_{l \neq i}{}^{'} \frac{\sqrt{3}\,\boldsymbol{\mu}_l\,\Phi_{iiil}}{12\,\omega_i^{3/2}\left(9\omega_i^2 - \omega_l^2\right)} \; , \label{eq:mu_3i_quart} \\
\bra{{\bf 0}} \hat{\boldsymbol{\mu}}^{(1)} \ket{{\bf 2}_i + {\bf 1}_j}_{\textup{quart}} &= \frac{\boldsymbol{\mu}_i\,\Phi_{iiij}}{4\,\omega_i\sqrt{\omega_j}\,(\omega_i + \omega_j)(3\omega_i + \omega_j)} 
+ \frac{\boldsymbol{\mu}_j\,\Phi_{iijj}}{16\,\omega_i^2\sqrt{\omega_j}\,(\omega_i + \omega_j)} \nonumber \\
&\quad + \sum_{l \neq i,j}{}^{'} \frac{\boldsymbol{\mu}_l\,\Phi_{iijl}}{4\,\omega_i\sqrt{\omega_j}\left[(2\omega_i + \omega_j)^2 - \omega_l^2\right]} \qquad (i \neq j) \; , \label{eq:mu_2i1j_quart} \\
\bra{{\bf 0}} \hat{\boldsymbol{\mu}}^{(1)} \ket{{\bf 1}_i + {\bf 1}_j + {\bf 1}_k}_{\textup{quart}} &= \frac{\sqrt{2}\,\boldsymbol{\mu}_i\,\Phi_{iijk}}{4\sqrt{\omega_i\omega_j\omega_k}\,(\omega_j + \omega_k)(2\omega_i + \omega_j + \omega_k)} 
+ \frac{\sqrt{2}\,\boldsymbol{\mu}_j\,\Phi_{ijjk}}{4\sqrt{\omega_i\omega_j\omega_k}\,(\omega_i + \omega_k)(\omega_i + 2\omega_j + \omega_k)} \nonumber \\
&\quad + \frac{\sqrt{2}\,\boldsymbol{\mu}_k\,\Phi_{ijkk}}{4\sqrt{\omega_i\omega_j\omega_k}\,(\omega_i + \omega_j)(\omega_i + \omega_j + 2\omega_k)} \qquad (i < j < k) \; , \label{eq:mu_1i1j1k_quart}
\end{align}
\end{widetext}
where the primed sums exclude any three-quantum Fermi-resonance denominators ($3\omega_i \approx \omega_l$ or $2\omega_i + \omega_j \approx \omega_l$). Beyond the 3M4T representation, a four-mode constant would add to Eq.~\eqref{eq:mu_1i1j1k_quart} the direct coupling of $\ket{{\bf 1}_i^{(0)} + {\bf 1}_j^{(0)} + {\bf 1}_k^{(0)}}$ to the bright states $\ket{{\bf 1}_l^{(0)}}$ ($l \neq i,j,k$), $\sum_l \boldsymbol{\mu}_l\Phi_{ijkl}/\{2\sqrt{2}\,\sqrt{\omega_i\omega_j\omega_k}\,[(\omega_i+\omega_j+\omega_k)^2-\omega_l^2]\}$, which is of the same perturbative order as the terms retained. Because the iterated cubic channel involves double sums over pairs of cubic force constants $\Phi_{abc}\Phi_{def}$ across all virtual intermediate configurations (carrying zero, two, or four quanta), it is evaluated most compactly via the already-constructed first-order state vectors $\ket{{\bf 0}^{(1)}}$ and $\ket{{\bf f}^{(1)}}$ [Eq.~\eqref{eq:n1}]:
\begin{widetext}
\begin{equation}
\label{eq:mu_3q_cub}
\bra{{\bf 0}} \hat{\boldsymbol{\mu}}^{(1)} \ket{{\bf f}}_{\textup{cub}} = \bra{{\bf 0}^{(1)}} \hat{\boldsymbol{\mu}}^{(1)} \ket{{\bf f}^{(1)}} 
+ \sum_{{\bf m}}{}^{'} \frac{\bra{{\bf 0}^{(1)}}\hat{H}^{(1)}\ket{{\bf m}^{(0)}}\bra{{\bf m}^{(0)}}\hat{\boldsymbol{\mu}}^{(1)}\ket{{\bf f}^{(0)}}}{E^{(0)}_{\bf 0}-E^{(0)}_{\bf m}}
+ \sum_{{\bf m}}{}^{'} \frac{\bra{{\bf 0}^{(0)}}\hat{\boldsymbol{\mu}}^{(1)}\ket{{\bf m}^{(0)}}\bra{{\bf m}^{(0)}}\hat{H}^{(1)}\ket{{\bf f}^{(1)}}}{E^{(0)}_{\bf f} - E^{(0)}_{\bf m}} \; ,
\end{equation}
\end{widetext}
where the first sum runs over virtual configurations $\ket{{\bf m}^{(0)}}$ differing by one quantum from $\ket{{\bf f}^{(0)}}$ and the second sum runs over single-quantum bright states $\ket{{\bf m}^{(0)}} = \ket{{\bf 1}_l^{(0)}}$ [cf.\ Eq.~\eqref{eq:dvpt2_3quanta}]. In the diagonal single-mode limit ($l=i$), Eq.~\eqref{eq:mu_3q_cub} reduces to the familiar anharmonic oscillator result $\bra{{\bf 0}} \hat{\boldsymbol{\mu}}^{(1)} \ket{{\bf 3}_i}_{\textup{cub,diag}} = \sqrt{3}\,\boldsymbol{\mu}_i\,\Phi_{iii}^2 / (96\,\omega_i^{11/2})$.\cite{bloino2015anharmonic}

\acknowledgments
We are grateful to Jacques K. Desmarais and Jean-Pierre Flament for insightful discussions. This research has received funding from the Project CH4.0 under the MUR program ``Dipartimenti di Eccellenza 2023-2027'' (CUP: D13C22003520001).

\bibliography{DatabaseBIBLIO-2}
\bibliographystyle{apsrev}

\end{document}